\documentclass[11pt,letterpaper,USenglish]{article}

\usepackage[utf8]{inputenc}
\usepackage[T1]{fontenc}
\usepackage{lmodern}
\usepackage{babel}
\usepackage[babel]{microtype}

\usepackage[margin=1in]{geometry}

\usepackage[skip=5pt plus 3pt minus 1pt,parfill=0pt]{parskip}
\makeatletter
\def\thm@space@setup{%
  \thm@preskip=\parskip \thm@postskip=0pt
}
\makeatother

\usepackage{amsmath}
\usepackage{amsthm}
\usepackage{mathtools}

\usepackage{amssymb}
\usepackage{bm,dsfont}
\usepackage{csquotes}
\usepackage{nicefrac}
\usepackage{soul}
\usepackage{array}

\usepackage[shortlabels]{enumitem}

\usepackage[small]{caption}
\usepackage{subcaption}
\usepackage{tikz}
\usepackage{pgfplots}
\pgfplotsset{compat=newest}
\definecolor{figmain}{HTML}{0071b2}   
\definecolor{figaccent}{HTML}{d55e00} 
\colorlet{figfill}{figmain!22}        
\colorlet{figguide}{black!55}         
\colorlet{figband}{black!70}          

\usepackage{wrapfig}

\usepackage{booktabs,tabularew}
\usepackage[para]{threeparttable}

\usepackage[ruled,linesnumbered,noline]{algorithm2e}

\usepackage[
 backend=biber,
 style=alphabetic,
 citetracker,
 hyperref=auto,
 maxcitenames=10, 
 minalphanames=3,
 maxalphanames=4,
 sorting=nyt,
 maxbibnames=12, 
 date=year,      
 isbn=false,     
 url=false,      
 doi=false,      
 eprint=false    
]{biblatex}
\newbibmacro{string+doiurl}[1]{%
  \iffieldundef{doi}{%
    \iffieldundef{url}{%
      #1
    }{%
      \href{\thefield{url}}{#1}%
    }%
  }{%
    \href{https://doi.org/\thefield{doi}}{#1}%
  }%
}

\renewbibmacro*{volume+number+eid}{%
  \printfield{volume}%
  \setunit*{\adddot}%
  \printfield{number}}

\newbibmacro*{eid-or-pages}{%
  \iffieldundef{eid}
    {\printfield{pages}}%
    {\printfield{eid}}}

\renewbibmacro*{note+pages}{%
  \printfield{note}%
  \setunit{\bibpagespunct}%
  \usebibmacro{eid-or-pages}%
  \newunit}

\renewbibmacro*{chapter+pages}{%
  \printfield{chapter}%
  \setunit{\bibpagespunct}%
  \usebibmacro{eid-or-pages}%
  \newunit}

\AtEveryCitekey{%
  \ifciteseen
    {\defcounter{maxnames}{2}}
    {}%
}

\DeclareFieldFormat%
[article,inbook,incollection,inproceedings,patent,thesis,unpublished]
  {title}{\usebibmacro{string+doiurl}{#1}}

\DeclareFieldFormat{eid}{art.~#1}

\usepackage[pdfusetitle]{hyperref}
\hypersetup{colorlinks,citecolor=green!60!black,linkcolor=blue!70!black,urlcolor=blue!70!black,breaklinks=true,hypertexnames=false}
\usepackage[capitalize,noabbrev,nameinlink]{cleveref}
\Crefname{condition}{Condition}{Conditions}
\usepackage{xurl}

\usepackage{xspace}
\usepackage{xcolor}

\definecolor{col1}{HTML}{56b3e9}
\definecolor{col2}{HTML}{e69f00}
\definecolor{col3}{HTML}{009e74}
\definecolor{col4}{HTML}{cc79a7}
\definecolor{col5}{HTML}{d55e00}
\definecolor{col6}{HTML}{0071b2}
\pgfplotsset{
    colormap={signalheat}{
        color(0cm)=(white);
        color(1cm)=(col1!70!white);
        color(2cm)=(col3!80!white);
        color(3cm)=(col2!85!white);
        color(4cm)=(col5)
    }
}

\newcommand{\alg}{{\mathrm{ALG}}}
\newcommand{\start}{\mathsf{start}}
\newcommand{\proc}{\mathsf{proc}}

\newcommand{\opt}{{\mathrm{OPT}}}
\newcommand{\lb}{\mathrm{LB}}

\usepackage[colorinlistoftodos,prependcaption,textsize=scriptsize]{todonotes}
\usepackage{aliascnt}
\theoremstyle{plain}
\newtheorem{theorem}{Theorem}
\newaliascnt{lemma}{theorem}
\newtheorem{lemma}[lemma]{Lemma}
\aliascntresetthe{lemma}
\newaliascnt{proposition}{theorem}
\newtheorem{proposition}[proposition]{Proposition}
\aliascntresetthe{proposition}
\newaliascnt{corollary}{theorem}

\aliascntresetthe{corollary}
\theoremstyle{definition}
\newtheorem*{definition}{Definition}
\theoremstyle{remark}
\newaliascnt{remark}{theorem}

\aliascntresetthe{remark}

\title{Deterministic Nonclairvoyant Flow-Time Scheduling}

\author{Sebastian Bruchhold\thanks{Institut für Informatik, Goethe-Universität Frankfurt, Germany (\texttt{\{bruchhold,f.eberle\}@em.uni-frankfurt.de}).} \and Franziska Eberle\texorpdfstring{\footnotemark[1]}{} \and Alexander Lindermayr\thanks{Institut für Mathematik, Technische Universität Berlin, Germany (\texttt{\{lindermayr,skutella\}@math.tu-berlin.de}).} \and Martin Skutella\texorpdfstring{\footnotemark[2]}{}}

\date{}

\begin{document}

\hypersetup{pageanchor=false}
\maketitle

\begin{abstract}
Minimizing the total flow time on a single machine is one of the most basic problems in online scheduling. In the nonclairvoyant setting, where the processing time of a job becomes known only when the job completes, Motwani, Phillips, and Torng (SODA'93) showed that every deterministic algorithm has a competitive ratio in $\Omega(n^{1/3})$, where $n$ is the number of jobs. This strong lower bound has motivated a rich literature on beyond-worst-case models, from speed augmentation (JACM'00) through predictions (STOC'21) to delayed signals (FOCS'25). Yet, for deterministic algorithms, the basic problem itself has seen no progress in more than 30 years. The best known upper bound is still~$n$, which every non-idling algorithm achieves.

We give the first deterministic nonclairvoyant algorithm with a sublinear competitive ratio and determine the best possible competitive ratio up to a constant factor. Our algorithm does not need to know~$n$ in advance and is~$O(n^{\sqrt2-1})$-competitive, where~$\sqrt2-1\approx0.414$. We show that no deterministic nonclairvoyant algorithm without this knowledge is~$o(n^{\sqrt2-1})$-competitive. Knowing~$n$ in advance provably helps, although only marginally. In this case, we obtain a competitive ratio in~$O((n\log n)^{2/5})$ and a lower bound of~$\Omega(n^{2/5})$.
\end{abstract}

\thispagestyle{empty}
\newpage
\setcounter{page}{1}
\hypersetup{pageanchor=true}

\section{Introduction}\label{sec:intro}

Minimizing the total flow time on a single machine is one of the most basic and central problems in online scheduling~\cite{PruhsST04}.
In this problem, jobs arrive online over time and can be preempted, that is, interrupted and resumed later.
The flow time of a job is the time between its release and its completion, and the goal is to minimize the sum of the flow times of all jobs. If the processing time of every job is known at its release, the Shortest Remaining Processing Time (SRPT) rule is optimal~\cite{Schrage68,Smith78}. In many systems, however, the processing time of a job is unknown until the job completes. For example, an operating system does not know how long a process will run~\cite{SilberschatzGG18}, and a data-center network does not know how much data a connection will transfer~\cite{BaiCCHTW15,ChowdhuryS15}.
This led to the study of \emph{nonclairvoyant} scheduling~\cite{MotwaniPT93,MotwaniPT94,ShmoysWW91,ShmoysWW95}, in which the algorithm learns the processing time of a job only when the job completes. Motwani, Phillips, and Torng~\cite{MotwaniPT94} showed that every deterministic nonclairvoyant algorithm has a competitive ratio in $\Omega(n^{1/3})$, where $n$ is the total number of jobs. For randomized algorithms against oblivious adversaries, the best possible ratio is in $\Theta(\log n)$~\cite{MotwaniPT94,KalyanasundaramP03,BecchettiL04}.

The importance of the problem and these strong lower bounds have made nonclairvoyant flow-time scheduling a prominent testing ground for beyond-worst-case models. 
Kalyanasundaram and Pruhs~\cite{KalyanasundaramP00} introduced speed augmentation and showed that, for every $\varepsilon>0$, there is a deterministic algorithm on a machine of speed $1+\varepsilon$ that is $O_\varepsilon(1)$-competitive against the optimal schedule on a unit-speed machine, that is, its competitive ratio is bounded by a function of~$\varepsilon$ only. Speed augmentation has since become a standard tool in nonclairvoyant scheduling~\cite{Edmonds00,BansalP10,EdmondsP12,ImMP11,ImKMP14,ImKM18} and beyond~\cite{ChadhaGKM09,AnandGK12,ChenIP25}.
Other models perturb the processing times randomly~\cite{BecchettiLMSV06} or give the algorithm partial information about them, such as their order of magnitude~\cite{BenderMR04,BecchettiLMP04}, possibly inaccurate predictions~\cite{AzarLT21,AzarLT22,ZhaoLZ22,GuptaKPW26}, or signals that arrive while a job is being processed~\cite{YingchareonthawornchaiT17,GuptaKLSY25,GuptaKLSY27,LindermayrSSS26}. Much of this work is recent, and many of these models admit deterministic algorithms whose guarantees do not depend on $n$ at all but on other model-specific parameters.

Despite this interest and these successful lines of research, there has been no progress for deterministic algorithms on the basic problem itself for more than 30 years. The best known upper bound on the competitive ratio of deterministic nonclairvoyant algorithms has remained~$n$. This is remarkable because this upper bound is trivial in the sense that it holds for every non-idling algorithm. The lower bound of~$\Omega(n^{1/3})$ has not been improved either. Thus, it has remained open what the best possible competitive ratio is, and even whether it is sublinear.

\subsection{Our Results}\label{sec:results}

We answer both questions. We give the first deterministic nonclairvoyant algorithm with a sublinear competitive ratio, and we show that its competitive ratio of~$O(n^{\sqrt2-1})$ is best possible up to a constant factor, where~$\sqrt2-1\approx0.414$. We also show that knowing~$n$ in advance helps, but only slightly, as the best possible exponent then drops to~$\frac25$. \Cref{tab:results} summarizes our bounds.

\begin{table}[t]
\centering
\begin{tabular}{@{}lcccc@{}}
\toprule
& \multicolumn{2}{c}{previous work} & \multicolumn{2}{c}{this paper}\\
\cmidrule(lr){2-3}\cmidrule(l){4-5}
& impossible & upper bound & impossible & upper bound\\
\midrule
$n$ unknown & $o(n^{1/3})$ & $n$ & $o(n^{\sqrt2-1})$ & $O(n^{\sqrt2-1})$\\
$n$ known & $o(n^{1/3})$ & $n$ & $o(n^{2/5})$ & $O((n\log n)^{2/5})$\\
\bottomrule
\end{tabular}
\caption{Bounds on the competitive ratio of deterministic nonclairvoyant algorithms for minimizing the total flow time on a single machine, with and without knowledge of the number $n$ of jobs.}
\label{tab:results}
\end{table}

Our main result concerns the standard setting of online scheduling, in which the algorithm does not know the number of jobs in advance.

\begin{theorem}\label{thm:intro-unknown}
For minimizing the total flow time on a single machine without knowing the number~$n$ of jobs in advance, the following holds.
\begin{enumerate}[label=(\roman*), ref=\thetheorem(\roman*), before=\crefalias{enumi}{theorem}]
    \item\label{thm:intro-main} There is a deterministic nonclairvoyant algorithm with a competitive ratio in~$O(n^{\sqrt2-1})$.
    \item\label{thm:lower-sqrt-two} No deterministic nonclairvoyant algorithm is~$o(n^{\sqrt{2}-1})$-competitive.
\end{enumerate}
\end{theorem}

\Cref{thm:intro-main} is the first sublinear upper bound for this problem. Our algorithm, which we call \emph{Capped Round Robin}, partitions the active jobs into groups and runs Round Robin on jobs of one group at a time. \Cref{thm:lower-sqrt-two} is the first improvement over the lower bound of~\cite{MotwaniPT94}. More precisely, for every deterministic nonclairvoyant algorithm, there are instances with arbitrarily many jobs on which its total flow time is at least~$n^{\sqrt2-1}/10$ times the optimum. Together, the two bounds close the gap between~$n^{1/3}$ and~$n$.

\paragraph{Knowing the number of jobs.}
The lower bound in~\Cref{thm:lower-sqrt-two} relies on two ways to end an instance that have very different numbers of jobs, so an algorithm that knows~$n$ in advance can tell them apart. We show that this knowledge indeed helps, and we determine by how much up to a logarithmic factor.

\begin{theorem}\label{thm:intro-known}
For minimizing the total flow time on a single machine, the following holds.
\begin{enumerate}[label=(\roman*), ref=\thetheorem(\roman*), before=\crefalias{enumi}{theorem}]
    \item\label{thm:intro-knownn} Given an upper bound~$N\ge n$, there is a deterministic nonclairvoyant algorithm with a competitive ratio in~$O((N\log N)^{2/5})$.
    \item\label{thm:lower-two-fifths} No deterministic nonclairvoyant algorithm is~$o(n^{2/5})$-competitive, even if it knows~$n$ in advance.
\end{enumerate}
\end{theorem}

If~$N\in O(n)$, the competitive ratio in~\cref{thm:intro-knownn} is in~$O((n\log n)^{2/5})\subseteq o(n^{\sqrt2-1})$, which is impossible without any knowledge of~$n$ by~\cref{thm:lower-sqrt-two}. Hence, knowing~$n$ helps, and even knowing it up to a constant factor suffices. The gain is small, as the two exponents differ by less than~$0.015$. Moreover, by~\cref{thm:lower-two-fifths} no knowledge of~$n$ lowers the exponent below~$\frac25$. For known~$n$, our upper and lower bounds differ only by a factor of~$O(\log^{2/5}n)$. Like the bound of~\cite{MotwaniPT94}, the lower bound of~$\Omega(n^{2/5})$ holds for every sufficiently large number of jobs, specifically, for every $n \geq 6$.
The algorithm is again Capped Round Robin, where we select algorithmic parameters based on $N$.

\paragraph{Parallel machines.}
Both algorithms extend to~$m$ identical parallel machines with preemption and migration. In~\Cref{thm:parallel}, we obtain the same upper bounds with~$n$ and~$N$ replaced by~$n/m$ and~$N/m$, respectively, with a constant guarantee when these ratios are bounded.

\subsection{Further Related Work}\label{sec:related}

\paragraph{Total completion time.}
If all jobs are released at time zero, the total flow time equals the total completion time of the jobs, and the problem is much better understood. Round Robin (RR), which shares the machine equally among all active jobs, is $2$-competitive, and no nonclairvoyant algorithm achieves a smaller constant~\cite{MotwaniPT94}. Proportional Fairness, which generalizes (Weighted) RR, retains the factor~$2$ for the total (weighted) completion time on a large class of polytope scheduling problems~\cite{BBEM12,JaegerLZ26,JaegerLM26}. This special case is also the basis of most work on nonclairvoyant scheduling with predictions~\cite{PurohitSK18,WeiZ20,ImKMP23,LindermayrM25,BenomarP24} and with delayed information~\cite{BenomarCLS25,GuptaKLSY25,CossonLLS26}.

\paragraph{Speed augmentation.}
With release dates, there are two classic nonclairvoyant algorithms that need different amounts of speed augmentation. Shortest Elapsed Time First (SETF) needs only speed $1+\varepsilon$ for $O_\varepsilon(1)$-competitiveness, for the total flow time~\cite{KalyanasundaramP00} as well as for $\ell_q$-norms of flow time~\cite{BansalP10}. In contrast, RR is $O_\varepsilon(1)$-competitive on a machine of speed $2+\varepsilon$~\cite{Edmonds00}, also for $\ell_q$-norms of flow time with a larger speed~\cite{ImKM15}, and it is not constant-competitive with speed at most~$2$~\cite{KalyanasundaramP00,Edmonds00}. Proportional Fairness retains the guarantee of RR with speed $2+\varepsilon$ for weighted flow time on the class of polytope scheduling problems mentioned above~\cite{JaegerLZ26}. More generally, speed augmentation makes constant competitive ratios possible for weighted flow time, also nonclairvoyantly~\cite{KimC03,BansalD07} and on unrelated machines~\cite{ChadhaGKM09,AnandGK12,ImKMP14,JaegerLZ26}. There is a nonclairvoyant algorithm that is $O(1/\varepsilon^2)$-competitive with speed $1+\varepsilon$, even for the total weighted flow time on unrelated machines~\cite{ImKMP14}, while a clairvoyant algorithm achieves the ratio $O(1/\varepsilon)$ with speed $1+\varepsilon$ on unrelated machines~\cite{AnandGK12}.

\paragraph{Weights and multiple machines.}
With job weights or multiple machines, constant competitive ratios are impossible without speed augmentation, even for clairvoyant algorithms. If jobs have weights, clairvoyant algorithms cannot be $O(1)$-competitive on a single machine~\cite{BansalC09,Lindermayr26}. The known competitive ratios are polylogarithmic in parameters such as the ratio of the largest to the smallest weight or processing time~\cite{ChekuriKZ01,BansalD07,AzarT18}. On $m$ identical machines, SRPT is $O(\log\min\{n/m,p_{\max}/p_{\min}\})$-competitive for the total flow time, where $p_{\max}$ and $p_{\min}$ are the largest and the smallest processing time, respectively, and this is best possible for clairvoyant online algorithms~\cite{LeonardiR07}. In the nonclairvoyant setting, Becchetti and Leonardi~\cite{BecchettiL04} showed that a variant of their randomized algorithm is $O(\log n\log\frac{n}{m})$-competitive against an oblivious adversary on $m$ identical machines. Our extension in~\Cref{sec:parallel} gives sublinear bounds for deterministic nonclairvoyant algorithms in this setting.

\subsection{Organization}
We introduce the model in~\Cref{sec:prelim} and analyze a simple variant of Round Robin in~\Cref{sec:warmup}. We describe Capped Round Robin in~\Cref{sec:algorithm-overview}. In~\Cref{sec:processing} we analyze a single phase and bound how much processing the active jobs can still receive at a given scale. In~\Cref{sec:count} we choose the threshold that determines when to run the top group, bound the sizes of the groups, and show that the analysis of a single phase applies to every phase. We combine these results in~\Cref{sec:analysis} to bound the total flow time and prove~\Cref{thm:intro-main}. In~\Cref{sec:knownn} we choose the processing bounds for a known upper bound on~$n$ and prove~\Cref{thm:intro-knownn}. We prove the lower bounds of~\Cref{thm:lower-sqrt-two,thm:lower-two-fifths} in~\Cref{sec:general-lower} and extend the algorithms to identical parallel machines in~\Cref{sec:parallel}.

\section{Model and Preliminaries}\label{sec:prelim}

We schedule~$n$ jobs online on a single machine of unit speed. Job~$j$ has release date~$r_j\ge0$ and processing time~$p_j>0$. We fix an order for simultaneous releases, so that the release order of the jobs is always well defined.

A schedule assigns a rate~$y_j(t)\ge0$ to each job~$j$ at time~$t$. We allow preemption and time sharing. The \emph{attained processing} of job~$j$ by time~$t\ge r_j$ is~$e_j(t)\coloneqq\int_{r_j}^t y_j(u)\,du$. We set~$e_j(t)=0$ before its release. A schedule is \emph{feasible} if
\begin{itemize}
    \item $\sum_j y_j(t)\le1$ at every time~$t$,
    \item $y_j(t)=0$ whenever~$t<r_j$, and
    \item every job~$j$ receives at least~$p_j$ units of processing by some finite time.
\end{itemize}
The completion time~$C_j$ is the first time at which~$e_j(C_j)=p_j$. We assume without loss of generality that~$y_j(t)=0$ for~$t\ge C_j$.

A job~$j$ is \emph{active}, or \emph{unfinished}, at time~$t$ if~$r_j\le t$ and~$e_j(t)<p_j$.
We write~$A(t)$ for the set of active jobs and~$a(t)\coloneqq |A(t)|$ for their number. A job~$j$ is \emph{running} at time~$t$ if~$y_j(t)>0$. We write~$r(t)$ for the number of running jobs. A schedule \emph{idles} at time~$t$ if~$\sum_j y_j(t)<1$. Otherwise, we say that the schedule (as well as the machine) is \emph{busy}. An algorithm is \emph{non-idling} if it is busy whenever a job is active. For a real number~$x$, we write~$(x)^+\coloneqq\max\{0,x\}$.

The flow time of job~$j$ is~$C_j-r_j$. We aim to minimize the total flow time. Write~$\alg$ for the total flow time of our schedule and~$\opt(I)$ for the minimum total flow time on instance~$I$, abbreviated to~$\opt$. For a fixed optimal schedule, let~$A^*(t)$ be its set of active jobs and~$a^*(t)\coloneqq |A^*(t)|$. Since each job is active from release until completion,
\begin{equation*}
    \alg=\sum_j (C_j-r_j)=\int_0^\infty a(t)\,dt\qquad\text{and}\qquad \opt=\int_0^\infty a^*(t)\,dt\,.
\end{equation*}

A \emph{nonclairvoyant} online algorithm chooses the rates at time~$t$ without knowing future releases or the processing times of active jobs. It learns~$p_j$ only when job~$j$ completes. Unless stated otherwise, the algorithm does not know~$n$ in advance. Its competitive ratio is a function of~$n$, namely the worst-case ratio, over all instances with~$n$ jobs, of its total flow time to~$\opt$. For a function~$f$, we call an algorithm~$O(f(n))$-competitive or~$o(f(n))$-competitive if its competitive ratio is in~$O(f(n))$ or in~$o(f(n))$, respectively. If the algorithm is given an upper bound~$N\ge n$, its competitive ratio may also depend on~$N$.

\paragraph{Round Robin.}
Recall that Round Robin (RR)~\cite{MotwaniPT94,ShmoysWW95} shares the machine equally among all active jobs. More generally, when we \emph{run} a set of~$r$ active jobs, we give each of them rate~$1/r$ and all other jobs rate~$0$.

\section{Warm-Up: The Median Rule}\label{sec:warmup}

As a warm-up, we modify Round Robin to obtain a simple deterministic nonclairvoyant algorithm with a sublinear competitive ratio for minimizing the total flow time.
We refer to this algorithm as the \emph{median rule} and show that it is $O(n / \log n)$-competitive.
Its analysis introduces the two tools that we use again for Capped Round Robin.
\begin{enumerate}[label=(T\arabic*), ref=(T\arabic*)]
    \item\label{tool:charging} \emph{Charging in release order.} We charge each running job for the processing that it and the running jobs released before it receive. This bounds the number of running jobs, integrated over time, whenever we can bound how much more processing the currently active jobs receive. If a constant fraction of the active jobs is running, this also bounds the flow time.
    \item\label{tool:remaining} \emph{Remaining work up to a cutoff.} For a cutoff~$\theta$, we compare the work remaining of the first~$\theta$ units of each job in our schedule and in an optimal schedule. This gives the bound on future processing that the charging requires.
\end{enumerate}

Whenever a job is active, let~$\mu$ be the median of the attained processing of the active jobs, taking the lower median when their number is even. The median rule runs RR on all active jobs whose attained processing is at most~$\mu$. In particular, a new arrival starts running immediately. Between releases and completions the running set can only grow, which happens when the running jobs catch up with a waiting job.
The median rule can be thought of as a variant of Latest Arrival Processor Sharing (LAPS)~\cite{EdmondsP12}, which at any time~$t$ runs the~$\lceil\beta a(t)\rceil$ most recently released active jobs for a fixed~$\beta\in(0,1]$. For the total flow time, LAPS is~$O_{\beta,\varepsilon}(1)$-competitive with speed~$1+\beta+\varepsilon$~\cite{EdmondsP12}.

The analysis uses two properties of the median rule. First, at least half of the active jobs are running. Second, for every~$\theta>0$, if some running job has attained~$\theta$ units of processing, then so have at least half of the active jobs. By the first property, we have~$a(t)\le 2r(t)$. We can therefore bound the flow time by counting just the running jobs, for which we use tool~\ref{tool:charging}.

The idea is to charge the same processing to several jobs. If we charged each running job only for its own processing, the total charge would grow at rate one, no matter how many jobs are running. Instead, we charge each running job for the processing that it and the running jobs released before it receive. If~$r$ jobs are running, each at rate~$1/r$, then the~$i$th of them in release order is charged at rate~$i/r$. These rates sum to~$(r+1)/2$, so the charges pay for at least half of the running jobs. 
In order to show that no single job is charged too much, we rely on the release order. 
When a job~$j$ runs for the first time, all jobs released before it have already arrived. Hence~$j$ is only ever charged for processing that jobs active at this time still receive, and this is the future processing that we assume to be bounded. Jobs that arrive after this time may also receive processing while~$j$ is running. We have no such bound on their processing, but~$j$ is not charged for it.

\begin{lemma}\label{lem:charging}
Let~$W$ be a measurable set of times such that, at every time~$t\in W$, we run RR on a nonempty subset of~$A(t)$. Let~$U\ge0$ be such that, for every~$t\in W$, the jobs in~$A(t)$ together receive at most~$U$ units of processing in~$W\cap[t,\infty)$. Then
\begin{equation*}
    \int_W r(t)\,dt\le 2nU\,.
\end{equation*}
\end{lemma}

\begin{proof}
We index the jobs in release order. At each time~$t\in W$, charge every running job~$j$ at the total rate given to the running jobs~$i\le j$. With~$r=r(t)$ jobs running, these rates sum to
\begin{equation*}
    \frac1r+\frac2r+\dots+\frac rr=\frac{r+1}2>\frac r2\,.
\end{equation*}
Hence~$\int_W r(t)/2\,dt$ is at most the total charge to all jobs, and it suffices to show that each job~$j$ is charged at most~$U$ in total.

Let~$t\in W$ be a time at which~$j$ runs. Every job~$i\le j$ that runs at time~$t$ or later satisfies~$r_i\le r_j\le t$ and is unfinished at time~$t$, so it belongs to~$A(t)$. By the hypothesis, the jobs in~$A(t)$ receive at most~$U$ units of processing in~$W\cap[t,\infty)$. Thus~$j$ is charged at most~$U$ from time~$t$ onward. This holds for every such~$t$. Letting~$t$ approach the infimum of these times shows that the total charge to~$j$ is at most~$U$.
\end{proof}

For the median rule, the lemma bounds the flow time that we accumulate during~$W$. It also bounds the length of~$W$. If at least~$s>0$ jobs are running throughout~$W$, then~$W$ has length at most~$2nU/s$, and we use the lemma in this form for Capped Round Robin. In both cases we need a small bound~$U$ on the future processing. The total processing time~$\sum_jp_j\le\opt$ is always such a bound, but for the median rule it only gives a competitive ratio of~$O(n)$.

Tool~\ref{tool:remaining} gives a better bound by comparing our schedule with an optimal schedule. Times at which the optimal schedule has many active jobs are expensive for the optimum as well, so we can afford them. At all other times the optimal schedule has few active jobs, but these can still have much work left if they are long. We therefore count only the work left on the first~$\theta$ units of each job, so that each active job of the optimal schedule contributes at most~$\theta$. Whenever we are busy and all running jobs are within their first~$\theta$ units, we reduce this work at rate one and do not fall further behind the optimal schedule. If some running job has attained~$\theta$, then so have at least half of the active jobs by the second property of the median rule, so few jobs are active if few jobs are that long. A small cutoff limits the contribution of the optimal schedule, and a large cutoff ensures that few jobs reach it. We choose~$\theta$ to balance these two goals, and we choose~$W$ such that no running job has attained~$\theta$ during~$W$. The work left on the first~$\theta$ units of the active jobs then bounds their future processing in~$W$.

\begin{proposition}\label{prop:median}
The median rule is~$O(n/\log n)$-competitive for minimizing the total flow time.
\end{proposition}

\begin{proof}
For~$n=1$ the median rule is optimal, so let~$n\ge2$. Fix an optimal schedule and let~$P\coloneqq\sum_jp_j\le\opt$. Consider an arbitrary cutoff~$\theta>0$ and let~$n_{\ge\theta}$ be the number of jobs of processing time at least~$\theta$. In both the algorithm's and the optimum's schedule, we count only the work left on the first~$\theta$ units of each active job. Formally, the \emph{remaining work up to~$\theta$} at time~$t$ in our schedule and in the optimal schedule is
\begin{equation*}
    R_\theta(t)\coloneqq\sum_{j\in A(t)} \bigl(\min\{p_j,\theta\}-e_j(t)\bigr)^+
    \quad\text{and}\quad
    R^*_\theta(t)\coloneqq\sum_{j\in A^*(t)} \bigl(\min\{p_j,\theta\}-e^*_j(t)\bigr)^+\,,
\end{equation*}
respectively, where~$e^*_j(t)$ denotes the attained processing of job~$j$ in the optimal schedule. We first show that at every time~$t$
\begin{equation}\label{eq:warmup}
    R_\theta(t)\le \theta \cdot n_{\ge\theta}+\theta \cdot a^*(t)\,.
\end{equation}
Every job contributes at most~$\theta$, so~$R^*_\theta(t)\le \theta a^*(t)$, and it suffices to show that~$R_\theta(t)-R^*_\theta(t)\le \theta n_{\ge\theta}$. This difference, the gap, measures how far we are behind the optimal schedule on the first~$\theta$ units of the jobs. We distinguish three kinds of times. If we idle, then no job is active and~$R_\theta(t)=0$. If some running job has attained~$\theta$, then~$\mu\ge \theta$, so at least half the active jobs have attained~$\theta$. These jobs have processing time at least~$\theta$, so there are at most~$n_{\ge\theta}$ of them. Only the other active jobs contribute to~$R_\theta(t)$, and these are at most as many. Hence~$R_\theta(t)\le \theta n_{\ge\theta}$. At all other times, every running job is unfinished and has attained less than~$\theta$, so~$R_\theta$ decreases at rate one. This is at least as fast as~$R^*_\theta$ decreases. Job releases add the same amount to both $R_\theta$ and $R^*_\theta$. Thus~$R_\theta-R^*_\theta$ does not increase at times of the third kind and is at most~$\theta n_{\ge\theta}$ at all other times, which proves~\eqref{eq:warmup}.

So far the cutoff~$\theta > 0$ was arbitrary. We now show that we can choose it such that
\begin{equation}\label{eq:cutoff}
    \frac{P}{n^{2/3}}\le\theta\le\frac{P}{n^{1/3}}\qquad\text{and}\qquad\theta n_{\ge\theta}\le\frac{3P}{\ln n}\,.
\end{equation}
The upper bound on~$\theta$ limits the contribution of the optimum's jobs to~\eqref{eq:warmup}, and the lower bound ensures that few jobs reach~$\theta$, so that no running job has attained~$\theta$ when many jobs are active. Suppose that no cutoff in the interval~$[P/n^{2/3},P/n^{1/3}]$ satisfies the second inequality in~\eqref{eq:cutoff}, that is,~$n_{\ge\theta}>3P/(\theta\ln n)$ throughout this interval. Job~$j$ is counted in~$n_{\ge\theta}$ exactly for~$\theta\le p_j$, so
\begin{equation*}
    P=\sum_jp_j=\int_0^\infty n_{\ge\theta}\,d\theta\ge\int_{P/n^{2/3}}^{P/n^{1/3}} n_{\ge\theta}\,d\theta>\frac{3P}{\ln n}\int_{P/n^{2/3}}^{P/n^{1/3}}\frac{d\theta}{\theta}=\frac{3P}{\ln n}\cdot\ln\bigl(n^{1/3}\bigr)=P\,,
\end{equation*}
a contradiction. Fix a cutoff~$\theta$ that satisfies~\eqref{eq:cutoff}.

To now bound the total flow time of the median rule, we first discard two sets of times. We are busy for exactly~$P$ time units, so the times with~$a(t)\le2n^{2/3}$ cost at most~$2n^{2/3}P$. The times with~$a^*(t)>\ln n$ have total length at most~$\opt/\ln n$ and cost at most~$n\opt/\ln n$. Let~$W$ consist of the remaining times. Throughout~$W$ we have~$a(t)>2n^{2/3}\ge2P/\theta\ge2n_{\ge\theta}$, where the second inequality is the lower bound on~$\theta$ in~\eqref{eq:cutoff} and the last one holds since each of the~$n_{\ge\theta}$ jobs contributes at least~$\theta$ to~$P$. Hence no running job has attained~$\theta$, since otherwise at least half the active jobs would be among the~$n_{\ge\theta}$ jobs of processing time at least~$\theta$. For every~$t\in W$, all processing that the jobs in~$A(t)$ receive in~$W\cap[t,\infty)$ therefore goes into their first~$\theta$ units and is at most~$R_\theta(t)$. By~\eqref{eq:warmup} and~\eqref{eq:cutoff}, this is at most~$3P/\ln n+\theta\ln n\in O(P/\ln n)$, using that $a^*(t) \leq \ln n$ and~$\theta\le P/n^{1/3}$.

Since~$a(t)\le 2r(t)$, \Cref{lem:charging} bounds the cost on~$W$ by~$O(nP/\ln n)$.
(The set $W$ is measurable as $a(t)$ and $a^*(t)$ change only finitely many times.)
Together with the discarded times and~$P\le\opt$, this proves the proposition.
\end{proof}

Our analysis gains only a logarithmic factor even though at least half of the active jobs always run. The reason is the bound~$\theta n_{\ge\theta}$ on the gap in~\eqref{eq:warmup}. The median rule leaves us to find a good cutoff in hindsight, and on some instances no cutoff in the interval~$[P/n^{2/3},P/n^{1/3}]$ beats the bound in~\eqref{eq:cutoff} by more than a constant factor. Suppose that the~$i$th largest processing time is proportional to~$1/i$. Then, up to rounding,~$n_{\ge\theta}$ is proportional to~$1/\theta$ throughout the interval, and~$P$ is~$\Theta(\log n)$ times the largest processing time. \emph{Every} cutoff there gives~$\theta n_{\ge\theta}\in\Theta(P/\log n)$ in~\eqref{eq:warmup}.

We would rather have the algorithm enforce a cutoff than search for one in the analysis. We call a bound on the attained processing of a job that the algorithm itself enforces a \emph{cap}. Under a cap of~$\theta$, no job is processed beyond its first~$\theta$ units, which the proof above could guarantee only on the set~$W$. To see how large a cap should be, note that the expensive times are those with many active jobs. Suppose that, without idling, we could give each job at most~$P/n^{3/2}$ processing while at least~$n/2$ jobs are active. Even without our two tools, all such times together would cost at most~$n\cdot n\cdot P/n^{3/2}=P\sqrt n$. But on~$n\ge2$ identical jobs released together this cap would prevent even the first completion. On that instance~$\opt\in\Theta(nP)$, so the cap should scale with~$\opt$ rather than with~$P$.

We will thus use an online estimate~$F$ of~$\opt$ and partition the jobs into groups, of which we run one group at a time.
Each group is associated with a \emph{scale}, which is used to determine the group's capacity and to set a cap for its jobs.
A group of scale~$k>1$ gives each job at most~$F/k^{3/2}$ processing and runs only while~$O(k)$ jobs are active. This bound on the cap comes from the calculation above with~$k$ in place of~$n$ and~$F$ in place of~$P$. An unfinished job reaching its cap moves to a group with a larger cap or with no cap at all. While a group with a larger cap runs, new arrivals may have to wait, and we can fall behind the optimal schedule on them. We therefore also bound the processing that this group receives before we move the waiting jobs into it. The moved jobs still have to wait, but they no longer count towards the gap for the group that they left. These two bounds give us control over the counterparts of both terms in~\eqref{eq:warmup}. The cap takes the role of the cutoff~$\theta$, and the bound on the processing before a move limits the gap. Unlike under the median rule, the running group need not contain half the active jobs, but a threshold on its size will ensure enough sharing for~\Cref{lem:charging}, which then bounds how long a large scale can run.

\section{Capped Round Robin}\label{sec:algorithm-overview}

Capped Round Robin keeps the active jobs in a stack of groups and, at any time, runs Round Robin either on the top group or on jobs of the group below it. New jobs enter the top group, and three moving rules send jobs down the stack. The schedule is divided into \emph{phases}. Each phase has a \emph{phase value}~$F$, our current estimate of~$\opt$, which sets the parameters of the processing and moving rules. When the estimate becomes too small, we increase it and rebuild the stack.

We describe the rules of a single phase in~\Cref{sec:single-phase}, the phases in~\Cref{sec:phase-changes}, and the order in which the rules apply in~\Cref{sec:events}. The rules involve two processing bounds per scale and a threshold. In this section we only say what they are used for. We specify them where the analysis first needs them, the processing bounds in~\Cref{sec:future} and the threshold in~\Cref{sec:selection}.

\subsection{A Single Phase}\label{sec:single-phase}

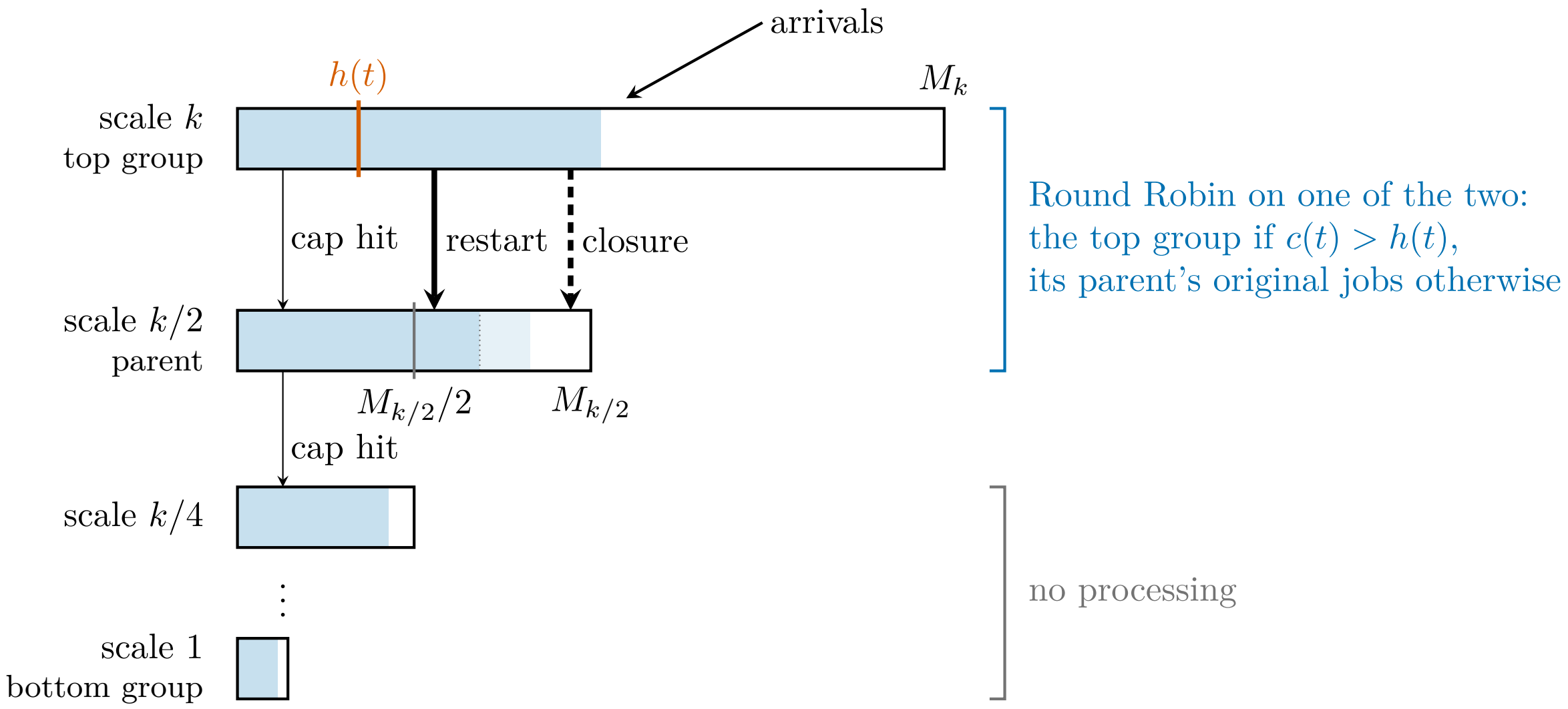
\begin{figure}[t]
\centering
\begin{tikzpicture}[x=1cm,y=1cm,>=stealth,font=\small]
  \def\hb{0.6}
  \fill[figfill] (0,4.5) rectangle (3.6,4.5+\hb);
  \draw[thick] (0,4.5) rectangle (7,4.5+\hb);
  \draw[figaccent,very thick] (1.2,4.5-0.08) -- (1.2,4.5+\hb+0.08);
  \node[above,figaccent,inner sep=2pt] at (1.2,4.5+\hb+0.06) {$h(t)$};
  \node[above,inner sep=2pt] at (7,4.5+\hb+0.06) {$M_k$};
  \node[left,align=right] at (-0.2,4.5+0.5*\hb) {scale $k$\\[-1pt]\footnotesize top group};
  \draw[->,thick] (5.2,5.95) -- (3.85,5.2);
  \node[right,inner sep=2pt] at (5.2,5.97) {arrivals};
  \fill[figfill] (0,2.5) rectangle (2.4,2.5+\hb);
  \fill[figfill!45] (2.4,2.5) rectangle (2.9,2.5+\hb);
  \draw[figguide,densely dotted] (2.4,2.5) -- (2.4,2.5+\hb);
  \draw[thick] (0,2.5) rectangle (3.5,2.5+\hb);
  \draw[figguide,thick] (1.75,2.5-0.08) -- (1.75,2.5+\hb+0.08);
  \node[below,inner sep=2pt] at (1.75,2.5-0.08) {$M_{k/2}/2$};
  \node[below,inner sep=2pt] at (3.5,2.5-0.08) {$M_{k/2}$};
  \node[left,align=right] at (-0.2,2.5+0.5*\hb) {scale $k/2$\\[-1pt]\footnotesize parent};
  \fill[figfill] (0,0.75) rectangle (1.5,0.75+\hb);
  \draw[thick] (0,0.75) rectangle (1.75,0.75+\hb);
  \node[left] at (-0.2,0.75+0.5*\hb) {scale $k/4$};
  \node at (0.45,0.33) {$\vdots$};
  \fill[figfill] (0,-0.75) rectangle (0.4,-0.75+\hb);
  \draw[thick] (0,-0.75) rectangle (0.5,-0.75+\hb);
  \node[left,align=right] at (-0.2,-0.75+0.5*\hb) {scale $1$\\[-1pt]\footnotesize bottom group};
  \draw[->] (0.45,4.5) -- (0.45,2.5+\hb);
  \node[right,inner sep=2pt] at (0.45,3.8) {cap hit};
  \draw[->,line width=1.6pt] (1.95,4.5) -- (1.95,2.5+\hb);
  \node[right,inner sep=3pt] at (1.95,3.8) {restart};
  \draw[->,line width=1.6pt,densely dashed] (3.3,4.5) -- (3.3,2.5+\hb);
  \node[right,inner sep=3pt] at (3.3,3.8) {closure};
  \draw[->] (0.45,2.5) -- (0.45,0.75+\hb);
  \node[right,inner sep=2pt] at (0.45,1.72) {cap hit};
  \draw[figmain,thick] (7.45,2.5) -- (7.6,2.5) -- (7.6,4.5+\hb) -- (7.45,4.5+\hb);
  \node[right,align=left,figmain,text width=5.9cm] at (7.7,3.8)
    {Round Robin on one of the two:\\ the top group if $c(t)>h(t)$,\\ its parent's original jobs otherwise};
  \draw[figguide,thick] (7.45,-0.75) -- (7.6,-0.75) -- (7.6,0.75+\hb) -- (7.45,0.75+\hb);
  \node[right,align=left,figguide,text width=5.9cm] at (7.7,0.3) {no processing};
\end{tikzpicture}
\caption{The stack while the top group has scale~$k$ (schematic; $h(t)\le k$ is far smaller than~$M_k$). Box widths are capacities, shaded parts current sizes. Arrivals enter the top group, and only the top group and the original jobs of its parent can run. The light part of the parent shows the jobs that have moved down and wait. Thin arrows: a single job moves down at a cap hit. Thick arrows: the whole top group moves down at a restart (the empty group stays) or at the closure (the group is removed).}
\label{fig:stack}
\end{figure}

The phase value~$F$ stays fixed throughout the phase. It determines a \emph{processing cap}~$B_k$ and a \emph{restart bound}~$D_k$ for each scale~$k>1$. \Cref{fig:stack} illustrates the rules of this subsection.

\paragraph{Stack.}
The groups of the stack have \emph{scales}~$1,2,4,8,\dots$ from bottom to top. A group of scale~$k$ \emph{fills} when an insertion brings its size to its \emph{capacity}~$M_k\coloneqq 2^{16}k$. Jobs also enter a group by moving down from the group above it, under the moving rules below. Such moves never count as insertions, and they can bring a group above its capacity. The factor~$2^{16}$ is chosen large enough that the jobs that move down into a group while it has the same group above it amount to at most a quarter of its capacity (\Cref{lem:moves}).

\paragraph{Insertions and rounds.}
Each phase starts with an empty bottom group. Insert arrivals one by one into the top group. When an insertion fills a group of scale~$k/2$, open an empty \emph{child} of scale~$k$ above it. The full group is its \emph{parent}, and the jobs that it contains at this moment are its \emph{original} jobs. As long as the child exists, the parent is not the top group and thus receives no insertions.

We call the lifetime of a group of scale~$k>1$ a \emph{round at scale~$k$}. A round ends when its group is removed, which happens at a closure, defined below, or at the end of the phase. We number the rounds separately at each scale, starting at one in each phase. When we open the group, we record the current time as~$\start(k)$. The \emph{age} of the round at time~$t$ is~$t-\start(k)$.

\paragraph{Processing.}
If no job is active, wait for the next arrival. If only the bottom group is present, run it. When there are at least two groups, write~$c(t)$ for the size of the top group, which we call the child. Run the child if~$c(t)$ strictly exceeds a threshold~$h(t)\ge0$, and run its parent otherwise. Running the parent means running only its original jobs. Jobs that move down into it during the round wait until the child is removed, so they do not slow down the original jobs. When the child runs,~$r(t)=c(t)>h(t)$. We say that \emph{scale~$k$ runs} when its group runs, either as the top group or as the parent. Remove each job when it completes.

\paragraph{Moves.}
Within a phase, a job changes its group only by a \emph{move} from some scale~$k>1$ down to scale~$k/2$. Three rules trigger moves. The first applies to single jobs at every scale~$k>1$, the other two to all jobs of the top group at once.
\begin{itemize}
    \item \emph{Cap hit.} As soon as an unfinished job~$j$ at a scale~$k>1$ reaches the processing cap~$B_k$, that is, as soon as~$e_j(t)=B_k$, move the job~$j$ down. The cap thus limits the total attained processing of a job at scale~$k$, including the processing that it received before it entered the group. This rule applies even when the group runs as a parent. The bottom group has no cap.
    \item \emph{Closure.} Suppose the top group has scale~$k>1$. As soon as its parent has at most~$M_{k/2}/2$ original jobs left, move the child's jobs down and remove the child. This ends the round.
    \item \emph{Restart.} Suppose again that the top group has scale~$k>1$. Its round keeps a \emph{processing counter}~$\proc(k)$, which is zero when the round starts and increases at rate one whenever the parent (at scale~$k/2$) runs. If~$\proc(k)$ reaches the restart bound~$D_k$ and the parent still has more than~$M_{k/2}/2$ original jobs, move the child's jobs down and keep the empty child. Reset~$\proc(k)$ to zero. The same round continues with~$\start(k)$ unchanged.
\end{itemize}
We call moves at restarts \emph{returns}. The returned jobs wait in the parent like all other jobs that move into it during the round. The purpose of a restart is to limit how far we can fall behind on the jobs of the top group. Right after the restart, this group contains only new arrivals, and the returned jobs count towards scale~$k/2$ (\Cref{sec:gap}).

By the closure rule, the parent at scale~$k/2$ has more than~$M_{k/2}/2$ original jobs whenever it runs. Since the child runs only if it is nonempty, the machine is busy whenever a job is active.

For a top group of scale~$k>1$, the threshold~$h(t)$ depends on the round number, the age of the round, and the ages at which it restarted. Between restarts it increases with the age until it reaches its maximum~$k$, and a restart can only lower it.

If an insertion fills the top group of scale~$k$, a new round starts at scale~$2k$. For $k>1$, the round at scale~$k$ then continues with~$\start(k)$ and~$\proc(k)$ unchanged, while scale~$k/2$ receives no processing. In particular, only the round of the top group can close or restart, since its parent is the only parent that can run.
Any round is \emph{open} before it closes or the phase ends.

\subsection{Phase Structure}\label{sec:phase-changes}

It remains to say how we choose the phase values, when a phase ends, and how we rebuild the stack.

\paragraph{Estimating the optimum.}
Ideally,~$F$ would be an upper bound on~$\opt$, which we do not know. What we do know at time~$t$ is how much processing each job has received. We therefore only ask that~$F$ bounds the optimum for this processing. Let~$I_t$ be the instance that consists of the jobs~$j$ released by time~$t$ with processing times set to~$e_j(t)$, where we omit jobs with~$e_j(t)=0$. Let~$\lb(t)\coloneqq\opt(I_t)$ be its minimum total flow time, which SRPT computes. Then
\begin{equation}\label{eq:observed}
    \sum_j e_j(t)\le \lb(t)\le\opt\,,
\end{equation}
since the flow time of a job is at least its processing time, and since shrinking or removing jobs cannot increase the optimum. Moreover,~$\lb(t)$ never decreases, and it grows continuously. Indeed, suppose that the jobs receive~$\varepsilon > 0$ additional units of processing in total. We can insert these units into an optimal schedule at the release dates of the jobs that receive them. This delays each completion by at most~$\varepsilon$, and a job that had received no processing before completes at most~$\varepsilon$ after its release.

\paragraph{Initialization.}
The first phase value comes from a short initialization. Wait for the first release and let $\ell \geq 1$ be the number of jobs released at that time. Run Round Robin until a further job arrives or one of the first $\ell$ jobs completes. Let~$\delta>0$ be the common attained processing of the~$\ell$ jobs at this time~$t$. Then~$I_t$ consists of~$\ell$ jobs of processing time~$\delta$ with a common release date, so~$\lb(t)=\ell(\ell+1)\delta/2$. Start the first phase with~$F=16\lb(t)$. Insert the \emph{survivors}, that is, the previously released jobs that are still unfinished, in release order into the stack, followed by any new arrivals.

\paragraph{Ending a phase.}
A phase ends as soon as~$\lb(t)$ reaches~$F$, and the last phase ends with the last completion. When~$\lb(t)$ reaches~$F$, we end all rounds, multiply~$F$ by~$16$, and \emph{rebuild} the stack as follows. Discard all groups and insert the survivors one by one into a fresh stack, by the same rule as for arrivals. The survivors of the old bottom group come first, then those of the old group of scale~$2$, and so on up the old stack, in release order within each old group. New arrivals follow after the rebuild. Since every new group fills to its capacity before the next one opens, a survivor can end up at a different scale than before.

\paragraph{Phase values.}
Let~$F_i$ be the value of~$F$ in the~$i$th phase. Every phase starts at a time~$t$ with~$F_i=16\lb(t)$. For the first phase this is the rule of the initialization. For~$i>1$, phase~$i$ starts when~$\lb(t)=F_{i-1}$, so~$F_i=16F_{i-1}=16\lb(t)$. Since~$\lb(t)\le\opt$ and the phase values grow geometrically, we conclude that
\begin{equation}\label{eq:phase-values}
    F_i\le16\opt\quad\text{for every phase~$i$}\qquad\text{and}\qquad\sum_i F_i \in O(\opt)\,.
\end{equation}
In particular, there are only finitely many phases. The initialization costs~$\ell^2\delta\le2\lb(t)\le2\opt$. It therefore remains to bound the flow time that we accumulate in each phase in terms of its value~$F$.

\subsection{Events}\label{sec:events}

The rules above take effect at discrete \emph{events}, and between two consecutive events the rates do not change. After initialization, an event occurs at every release, completion, and cap hit, whenever the threshold~$h(t)$ rises to the size of the top group, and whenever~$\lb(t)$ reaches~$F$ or~$\proc(k)$ reaches~$D_k$ for some scale~$k>1$. At each event, we apply the rules in the following order.
\begin{enumerate}
    \item Update the attained processing and remove the completed jobs.
    \item If~$\lb(t)=F$, start a new phase and rebuild the stack from the survivors as described in~\Cref{sec:phase-changes}. Otherwise move down each job that has reached its cap. Then, if the top group has scale~$k>1$, close it if its parent has at most~$M_{k/2}/2$ original jobs, and otherwise restart if~$\proc(k)=D_k$.
    \item Insert the new arrivals in order, opening a child whenever a group fills. Then choose the group to run as described in~\Cref{sec:single-phase}.
\end{enumerate}
If~$\lb(t)=F$, the rebuild thus replaces all moves that are due at this event. Otherwise at most one round closes. Indeed, right after a closure, the parent of the new top group, if there is one, has not run since the closed round started, so it still has more than half of its original jobs. When we speak of the stack or of the jobs of a group at time~$t$, we mean the state after the event at time~$t$ has been processed. In particular, the time at which a phase ends no longer belongs to this phase.

\section{Bounding Future Processing}\label{sec:processing}

To analyze Capped Round Robin, we have to understand how much flow time we accumulate in a phase of value~$F$. We will see in~\Cref{sec:properties} that only~$O(k)$ jobs are active while scale~$k$ runs. Since the machine is busy for at most~$F$ time units in the phase by~\eqref{eq:observed}, the small scales are cheap, and it remains to show that large scales do not run for long. For this we use the two tools of~\Cref{sec:warmup}. Charging in release order~\ref{tool:charging} bounds the running time of a scale if we know how much more processing the active jobs can receive at this scale and how many jobs share the machine. This section bounds the former, \Cref{sec:count} the latter, and \Cref{sec:analysis} combines the two bounds.

The main result of this section is~\Cref{lem:future}. Let~$T$ be the end of the phase, and let~$a^\sigma(t)$ be the number of active jobs at time~$t$ in an optimal schedule~$\sigma$ for the instance~$I_T$ from~\Cref{sec:phase-changes}, that is, for the processing that the jobs have received by time~$T$. We show that the jobs that are active at time~$t$ together receive at most~$2D_k+B_ka^\sigma(t)$ further units of processing at scale~$k$ in the phase. The cap~$B_k$ limits how much of our future processing each active job of~$\sigma$ accounts for, and the restart bound~$D_k$ limits how far we fall behind~$\sigma$.

We first specify the processing bounds in~\Cref{sec:future}. Then we analyze one phase at a time. All that we need to know about the earlier phases are two bounds that hold when the phase starts, one on the attained processing of the jobs that it takes over and one on how far we are behind. We state them as \emph{start conditions} in~\Cref{sec:start,sec:gap} and call a phase \emph{regular} if it satisfies them. All statements of this section and of~\Cref{sec:choices,sec:caps,sec:properties} concern a regular phase. In~\Cref{sec:transfer} we then show that every phase is regular.

\subsection{Processing Bounds}\label{sec:future}

We now specify the two \emph{processing bounds}, the cap~$B_k$ and the restart bound~$D_k$. For each scale~$k$, we choose a parameter~$\lambda_k$. In a phase of value~$F$, we then set
\begin{equation}\label{eq:parameters}
    B_k\coloneqq\frac{F\lambda_k}{k^2}\qquad\text{and}\qquad D_k\coloneqq\frac{F}{k\lambda_k}\,.
\end{equation}
For~$\lambda_k=\sqrt k$, both bounds equal the cap~$F/k^{3/2}$ from~\Cref{sec:warmup}. In general, the product~$B_kD_k=F^2/k^3$ does not depend on~$\lambda_k$, so~$\lambda_k$ trades the two bounds against each other. Decreasing~$\lambda_k$ lowers the cap and raises the restart bound. A lower cap means that each active job of the optimum accounts for less of our future processing, but also that jobs reach the cap sooner. A larger restart bound means that each restart requires more processing of the parent, but also that we can fall further behind the optimum between restarts. Our analysis does not allow a product~$B_kD_k$ of smaller order, since the count in~\Cref{lem:caps} would then no longer give~$O(k)$ cap hits per round.

We choose~$\lambda_k$ in~\Cref{sec:combining} for unknown~$n$ and in~\Cref{sec:known-active} for a known upper bound on~$n$. Both choices depend only on~$k$ and, in the second case, on the given upper bound, so the algorithm can compute them. The analysis common to both choices assumes only that, for every scale~$k$,
\begin{equation}\label{eq:lambda-properties}
    1\le\lambda_k\le\sqrt k\,,\qquad \lambda_k\le\lambda_{2k}\le2\lambda_k\,,\qquad\text{and}\qquad k\le\lambda_k^3\ \text{ or }\ n\le k\lambda_k^2\,.
\end{equation}
By the second condition, doubling the scale decreases each processing bound by a factor between two and four, that is,
\begin{equation}\label{eq:doubling}
    \frac{B_k}4\le B_{2k}=\frac{F\lambda_{2k}}{4k^2}\le\frac{B_k}2\qquad\text{and}\qquad\frac{D_k}4\le D_{2k}=\frac{F}{2k\lambda_{2k}}\le\frac{D_k}2\,.
\end{equation}
In particular, both bounds are decreasing in the scale. The first condition forces~$\lambda_1=1$, so~$B_1=D_1=F$. The bottom group with $k=1$ has neither a cap nor restarts, and we use $B_1$ and $D_1$ only in the analysis. The third condition is needed only to count the cap hits in~\Cref{lem:caps}, where we use it in the equivalent form
\begin{equation}\label{eq:lambda-caps}
    \min\{F,nB_k\}\le kB_k\lambda_k^2\,.
\end{equation}
Indeed, since~$F=k^2B_k/\lambda_k$, we have~$F\le kB_k\lambda_k^2$ if and only if~$k\le\lambda_k^3$, and~$nB_k\le kB_k\lambda_k^2$ if and only if~$n\le k\lambda_k^2$.

\subsection{The Start of a Phase}\label{sec:start}

Fix a phase of value~$F$ with processing bounds~$B_k$ and~$D_k$, and let~$t_0$ be the time at which it starts. At time~$t_0$ the stack has just been built. The survivors, followed by the arrivals at time~$t_0$, have been inserted one by one into an empty stack. Hence the phase begins like a sequence of arrivals at time~$t_0$. Every group below the top holds exactly its capacity, all its jobs are original, and every round that is open at time~$t_0$ has just started. Unlike arrivals, however, the survivors were released earlier and can bring attained processing along. The two start conditions limit the effect of this.

The first condition concerns the caps. To count the cap hits in~\Cref{sec:caps}, we will need that each job reaching the cap~$B_k$ has received at least~$B_k/2$ units of processing at scale~$k$ itself. We therefore ask that no job starts the phase more than halfway to its cap.
\begin{equation}\tag{E}\label{eq:start-entry}
    \text{Every job at a scale~$k>1$ at time~$t_0$ has attained at most~$B_k/2$ units of processing.}
\end{equation}
For jobs that enter a group later, the same bound follows from the rules, since the cap at scale~$2k$ is at most half the cap at scale~$k$.

\begin{lemma}\label{lem:entry}
Consider a phase that satisfies~\eqref{eq:start-entry}. Whenever a job enters a group of scale~$k>1$ during the phase, its attained processing is at most~$B_k/2$.
\end{lemma}

\begin{proof}
A job enters a group at the start of the phase, as a new arrival, or by a move from the group above. We argue by induction over the events. At the start of the phase, the claim is~\eqref{eq:start-entry}. A new arrival has received no processing. By induction, a job that moves down from scale~$2k$ entered that group with at most~$B_{2k}/2$ units of processing, and it leaves the group at the latest when it reaches the cap~$B_{2k}$. It therefore moves down with at most~$B_{2k}$ units of processing, and~$B_{2k}\le B_k/2$ by~\eqref{eq:doubling}.
\end{proof}

Together with the cap rule, the lemma shows that a job at a scale~$k>1$ has attained at most~$B_k$ units of processing at any time, and less than~$B_k$ whenever it runs.

\subsection{The Gap to a Reference Schedule}\label{sec:gap}

To bound the future processing at scale~$k$, we now use tool~\ref{tool:remaining} for the groups at scales~$k$ and above. In~\Cref{sec:warmup} we compared our schedule with an optimal schedule for the whole instance. Here the phase value~$F$ only bounds the optimum for what we have processed so far, so we compare with schedules for the instances~$I_T$ from~\Cref{sec:phase-changes}. Recall that~$I_T$ consists of the jobs that we have processed by time~$T$, and that the processing time of job~$j$ in~$I_T$ is~$e_j(T)$. A \emph{reference} for a phase is a pair~$(T,\sigma)$ of a time~$T$ that is not before the end of the phase and a feasible schedule~$\sigma$ for~$I_T$. To analyze the phase itself, we will take the end of the phase for~$T$ and an optimal schedule for~$\sigma$. A later time~$T$ is needed only in~\Cref{sec:transfer}, where we compare two consecutive phases with the same reference.

Fix a reference~$(T,\sigma)$, a scale~$k$, and a cutoff~$\theta>0$. Let~$A_{\ge k}(t)\subseteq A(t)$ consist of the active jobs at scales~$k$ and above at time~$t$. As in~\Cref{sec:warmup}, we count only the work left on the first~$\theta$ units of each job, now with respect to the instance~$I_T$. In our schedule we count only the jobs in~$A_{\ge k}(t)$, and in the schedule~$\sigma$ we count all jobs released so far. Thus, for a time~$t<T$ in the phase, let
\begin{equation*}
    R_{k,\theta}(t)\coloneqq\sum_{j\in A_{\ge k}(t)}\bigl(\min\{e_j(T),\theta\}-e_j(t)\bigr)^+
    \quad\text{and}\quad
    R^\sigma_\theta(t)\coloneqq\sum_{j\colon r_j\le t}\bigl(\min\{e_j(T),\theta\}-e^\sigma_j(t)\bigr)^+\,,
\end{equation*}
where~$e^\sigma_j(t)$ denotes the attained processing of job~$j$ in the schedule~$\sigma$, which is zero for the jobs that are not part of~$I_T$. For~$k=1$ we have~$A_{\ge1}(t)=A(t)$, and we use the same definitions at every time~$t<T$, also before the phase. We need these earlier times only for~$k=1$ in the proof of~\Cref{lem:gap}.

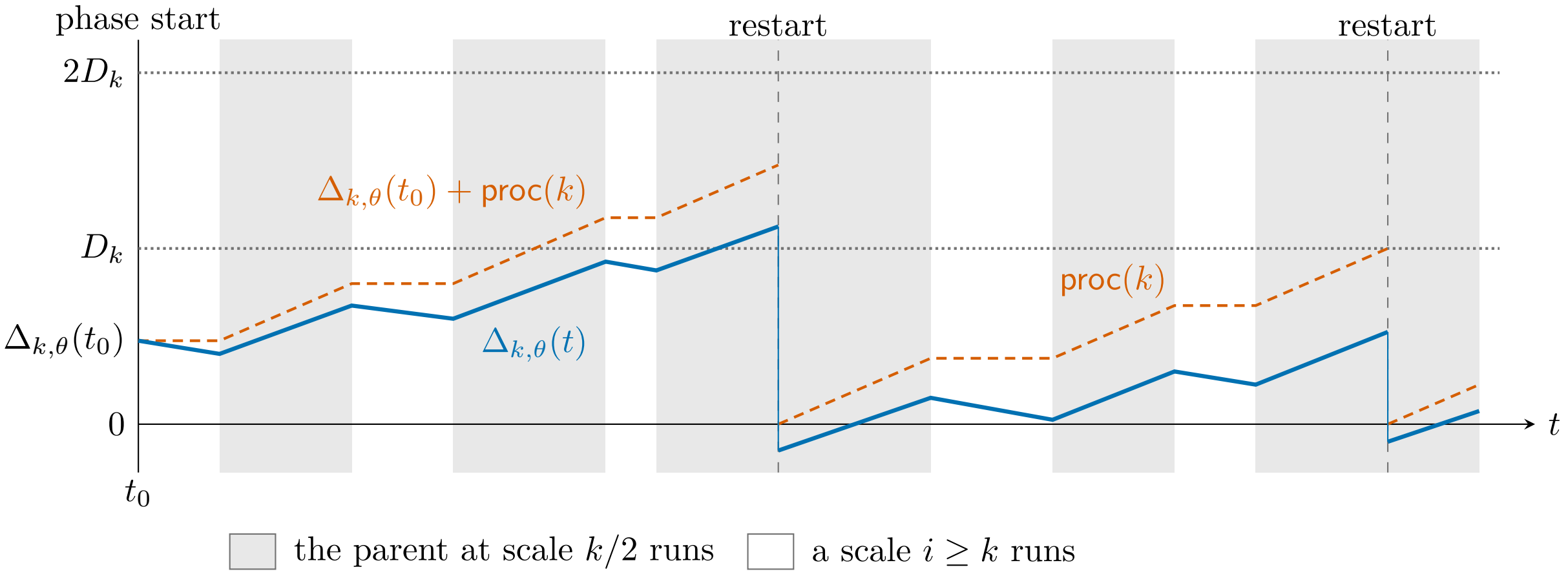
\begin{figure}[t]
\centering
\begin{tikzpicture}[x=1.04cm,y=0.45cm,>=stealth,font=\small]
  \foreach \a/\b in {0.8/2.1,3.1/4.6,5.1/6.3,6.3/7.8,9.0/10.2,11.0/12.3,12.3/13.2}
    \fill[black!9] (\a,-1.1) rectangle (\b,8.75);
  \draw[->] (0,0) -- (13.75,0) node[right] {$t$};
  \draw (0,-1.1) -- (0,8.75);
  \draw[figguide,densely dotted,thick] (0,4) -- (13.4,4);
  \draw[figguide,densely dotted,thick] (0,8) -- (13.4,8);
  \node[left] at (0,8) {$2D_k$};
  \node[left] at (0,4) {$D_k$};
  \node[left] at (0,1.9) {$\Delta_{k,\theta}(t_0)$};
  \node[left] at (0,0) {$0$};
  \node[below,inner sep=2pt] at (0,-1.1) {$t_0$};
  \foreach \t in {6.3,12.3} {
    \draw[figguide,dashed] (\t,-1.1) -- (\t,8.75);
    \node[above,inner sep=1pt] at (\t,8.75) {restart};
  }
  \node[above,inner sep=1pt] at (0,8.75) {phase start};
  \draw[figaccent,thick,densely dashed]
    (0,1.9) -- (0.8,1.9) -- (2.1,3.2) -- (3.1,3.2) -- (4.6,4.7) -- (5.1,4.7) -- (6.3,5.9);
  \draw[figaccent,thick,densely dashed]
    (6.3,0) -- (7.8,1.5) -- (9.0,1.5) -- (10.2,2.7) -- (11.0,2.7) -- (12.3,4.0);
  \draw[figaccent,thick,densely dashed] (12.3,0) -- (13.2,0.9);
  \node[figaccent,above left,inner sep=2pt] at (4.5,4.7) {$\Delta_{k,\theta}(t_0)+\proc(k)$};
  \node[figaccent,above left,inner sep=2pt] at (10.2,2.7) {$\proc(k)$};
  \draw[figmain,very thick]
    (0,1.9) -- (0.8,1.6) -- (2.1,2.7) -- (3.1,2.4) -- (4.6,3.7) -- (5.1,3.5) -- (6.3,4.5);
  \draw[figmain,very thick]
    (6.3,-0.6) -- (7.8,0.6) -- (9.0,0.1) -- (10.2,1.2) -- (11.0,0.9) -- (12.3,2.1);
  \draw[figmain,very thick] (12.3,-0.4) -- (13.2,0.3);
  \draw[figmain,thin] (6.3,4.5) -- (6.3,-0.6);
  \draw[figmain,thin] (12.3,2.1) -- (12.3,-0.4);
  \node[figmain,below right,inner sep=2pt] at (3.3,2.4) {$\Delta_{k,\theta}(t)$};
  \fill[black!9] (0.9,-3.3) rectangle (1.35,-2.5);
  \draw[figguide] (0.9,-3.3) rectangle (1.35,-2.5);
  \node[right] at (1.4,-2.9) {the parent at scale~$k/2$ runs};
  \draw[figguide] (6.0,-3.3) rectangle (6.45,-2.5);
  \node[right] at (6.5,-2.9) {a scale~$i\ge k$ runs};
\end{tikzpicture}
\caption{Falling behind the reference in a round at scale~$k>1$ that starts together with a regular phase at time~$t_0$ (schematic). The gap~$\Delta_{k,\theta}(t)$, for $\theta \geq B_k$, grows only while the parent at scale $k/2$ runs (shaded), at rate at most one, and a restart makes it nonpositive. Since~$\Delta_{k,\theta}(t_0)\le D_k$ by~\eqref{eq:start-gap}, we have~$\Delta_{k,\theta}(t)\le\Delta_{k,\theta}(t_0)+\proc(k)\le2D_k$ until the first restart and~$\Delta_{k,\theta}(t)\le\proc(k)\le D_k$ afterwards (dashed), which is the bound of~\Cref{lem:gap}. A round opened by an arrival also begins with a nonpositive gap.}
\label{fig:gap}
\end{figure}

We want to understand how far we can fall behind the fixed reference~$(T,\sigma)$, that is, how large the \emph{gap}~$\Delta_{k,\theta}(t)\coloneqq R_{k,\theta}(t)-R^\sigma_\theta(t)$ can become. All three quantities depend on the reference, also where the notation does not show it. Suppose that~$\theta\ge B_k$. Then all processing at scales~$k$ and above goes into the first~$\theta$ units of the jobs, so we do not fall further behind while such a scale runs. As~\Cref{fig:gap} illustrates, during a round at scale~$k>1$ the gap thus grows only while the parent at scale~$k/2$ runs, and a restart empties~$A_{\ge k}$ before new arrivals enter and thus makes the gap nonpositive. A round at scale~$k$ can begin with a positive gap only if it starts together with the phase, where the survivors bring the gap along. Our second start condition limits this gap. Unlike~\eqref{eq:start-entry}, it depends on the reference, and we ask for it for every reference. We say that scale~$k$ is \emph{present} at time~$t$ if the stack contains a group of scale~$k$ at time~$t$.

\begin{definition}[Regular phase]
A phase with start~$t_0$ is \emph{regular} if it satisfies~\eqref{eq:start-entry} and if each of its references~$(T,\sigma)$ satisfies
\begin{equation}\tag{G}\label{eq:start-gap}
    \Delta_{k,\theta}(t_0)\le D_k\quad\text{for every scale~$k>1$ present at time~$t_0$ and every cutoff~$\theta\ge B_k$.}
\end{equation}
\end{definition}

In a regular phase, restarts keep the gap bounded at all times.

\begin{lemma}\label{lem:gap}
Consider a regular phase and one of its references~$(T,\sigma)$. Let scale~$k$ be present at a time~$t<T$ in the phase. Then~$\Delta_{k,\theta}(t)\le2D_k$ for every cutoff~$\theta\ge B_k$.
\end{lemma}

\begin{proof}
After the start of the phase, only arrivals enter~$A_{\ge k}$, since moves lead down the stack. Arrivals add at most as much to~$R_{k,\theta}$ as to~$R^\sigma_\theta$, and a job that leaves~$A_{\ge k}$ can only decrease~$R_{k,\theta}$. While a scale~$i\ge k$ runs, every running job has attained less than~$B_i\le B_k\le\theta$. For~$i>1$ this holds by~\Cref{lem:entry} and the cap rule. For~$i=1$ it holds by~\eqref{eq:observed}, since~$\sum_j e_j(s)\le\lb(s)<F=B_1$ at every time~$s$ before the end of the phase. A running job~$j$ has also attained less than~$e_j(T)$, since it keeps running until the next event and thus receives further processing before time~$T$. Hence~$R_{k,\theta}$ decreases at rate one, at least as fast as~$R^\sigma_\theta$. While we are busy, the gap~$\Delta_{k,\theta}$ can therefore grow only while a scale below~$k$ runs, and then at rate at most one.

For~$k=1$, there is no such scale, and we need no start condition. All our processing up to time~$t$, also during the initialization and in earlier phases, went into the first~$\theta$ units of the jobs, since $\sum_j e_j(t) \leq \lb(t) \leq F = B_1 \leq \theta$ by~\eqref{eq:observed}.
Thus~$R_{1,\theta}$ decreased at rate one, at least as fast as~$R^\sigma_\theta$, whenever a job was active, and it was zero otherwise. Arrivals add the same amount to both, so~$\Delta_{1,\theta}(t)\le0$.

For~$k>1$, we are busy as long as scale~$k$ is present, since its parent has original jobs left. The only scale below~$k$ that can run is this parent, for at most~$D_k$ time units until the next restart or the end of the round. The gap~$\Delta_{k,\theta}$ thus grows by at most~$D_k$ in this time. Right after a restart, and right after an opening by an arrival during the phase,~$A_{\ge k}$ contains only new arrivals, so the gap~$\Delta_{k,\theta}$ is nonpositive and then stays at most~$D_k$ until the next restart or the end of the round. If the round at scale~$k$ started together with the phase, then the gap~$\Delta_{k,\theta}$ is at most~$D_k$ at time~$t_0$ by~\eqref{eq:start-gap}, and hence at most~$2D_k$ until the first restart of this round.
\end{proof}

\subsection{Future Processing Bound}\label{sec:srpt-comparison}

We return to the phase itself. From now on,~$T$ denotes the end of the regular phase under consideration, and we compare with one fixed optimal schedule~$\sigma$ for~$I_T$. Let~$a^\sigma(t)$ be the number of active jobs at time~$t$ in~$\sigma$. Since a phase ends as soon as~$\lb(t)$ reaches~$F$, we have~$\lb(T)\le F$, and by~\eqref{eq:observed}
\begin{equation}\label{eq:horizon}
    \sum_j e_j(T)\le\lb(T)\le F\qquad\text{and}\qquad\int_0^\infty a^\sigma(t)\,dt=\lb(T)\le F\,.
\end{equation}
Thus~$F$ pays for our total processing as well as for the flow time of the optimal schedule. With the cutoff~$\theta=B_k$, the remaining work~$R_{k,B_k}(t)$ bounds how much processing the active jobs can still receive at scale~$k$. The bound on the gap from~\Cref{lem:gap} therefore turns into a bound on future processing.

\begin{lemma}\label{lem:future}
Let scale~$k$ be present at a time~$t<T$ in a regular phase with end~$T$, and let~$a^\sigma(t)$ be the number of active jobs at time~$t$ in the fixed optimal schedule~$\sigma$ for~$I_T$. Then the jobs in~$A(t)$ together receive at most
\begin{equation*}
    2D_k+B_k a^\sigma(t)
\end{equation*}
units of processing at scale~$k$ from time~$t$ until the end of the phase.
\end{lemma}

\begin{proof}
Within a phase, jobs move only down. Hence, among the jobs in~$A(t)$, only those in~$A_{\ge k}(t)$ can receive processing at scale~$k$ after time~$t$. They receive this processing only within their first~$B_k$ units, by~\Cref{lem:entry} and the cap rule for~$k>1$ and by~\eqref{eq:horizon} for~$k=1$, where~$B_1=F$. A job~$j\in A_{\ge k}(t)$ thus receives at most~$(\min\{e_j(T),B_k\}-e_j(t))^+$ units of it, and these amounts sum to~$R_{k,B_k}(t)$. By~\Cref{lem:gap} we have~$R_{k,B_k}(t)\le2D_k+R^\sigma_{B_k}(t)$. Each of the~$a^\sigma(t)$ active jobs of the optimal schedule contributes at most~$B_k$ to~$R^\sigma_{B_k}(t)$. All other released jobs contribute nothing, since~$\sigma$ has completed them or they are not part of~$I_T$.
Thus $R_{k,B_k}(t)\le2D_k+B_k a^\sigma(t)$.
\end{proof}

The bound of~\Cref{lem:future} is the counterpart of the bound~$\theta n_{\ge\theta}+\theta a^*(t)$ in~\eqref{eq:warmup}. The cap~$B_k$ replaces the cutoff~$\theta$, and the term~$2D_k$ replaces~$\theta n_{\ge\theta}$ and bounds how far we can fall behind the optimum. In the warm-up this gap depended on the instance, and we could only choose~$\theta$ in hindsight. Here the algorithm enforces both, the cap directly and the bound on the gap through the restarts. One~$D_k$ bounds the growth of the gap between restarts, and the other accounts for what a round may inherit at the start of the phase.

\section{Choosing the Threshold \texorpdfstring{$h(t)$}{h(t)}}\label{sec:count}

By~\Cref{lem:future}, we know how much more processing the active jobs can receive at a given scale. For the charging argument we also need that many jobs share the machine, and it is the threshold~$h(t)$ that has to ensure this. Recall from~\Cref{sec:single-phase} that, when the top group has scale~$k>1$, we run this child only while its size~$c(t)$ exceeds~$h(t)$, and its parent otherwise. In this section we specify~$h(t)$. A high threshold makes many jobs share the machine when the child runs. But the parent runs just before a restart, when the child can still have as many jobs as the threshold allows. All of them return to the parent, whose size should remain~$O(k)$. Thus a threshold that is always of order~$k$ could return too many jobs in a round with many restarts.

Our threshold starts at zero and rises with the age of the round, but each restart can lower it. To analyze a round at scale~$k$, we use the bound on future processing from~\Cref{lem:future} twice. Applied to the parent at scale~$k/2$, it limits the number of restarts, which bounds the returns and guarantees the sharing that we need in~\Cref{sec:analysis}. Applied to scale~$k$ itself, it limits how many jobs can still receive much processing at this scale, which bounds the cap hits. Together the two bounds show that only~$O(k)$ jobs move from scale~$k$ down to scale~$k/2$ in a round at scale~$k$, which keeps the groups small. In~\Cref{sec:choices,sec:caps,sec:properties} we consider a regular phase with end~$T$ and the optimal schedule~$\sigma$ for~$I_T$ fixed in~\Cref{sec:srpt-comparison}. In~\Cref{sec:transfer} we use the bound on the group sizes in one phase to show that the next phase is regular, so every phase is regular by induction.

\subsection{The Threshold Rule}\label{sec:selection}

Consider the~$q$th round at scale~$k>1$ in a phase of value~$F$, and let~$\beta\coloneqq4q$. The threshold~$h(t)$ is the larger of a linear and a logarithmic term in the \emph{scaled age}~$w(t)$ of the round, but at most~$k$. The logarithmic term also depends on the \emph{restart penalty}~$z$, which grows at every restart. The scaled age at time~$t$ is
\begin{equation}\label{eq:scaled-age}
    w(t)\coloneqq\frac{\rho_k}F\bigl(t-\start(k)\bigr)\,,\qquad\text{where}\quad\rho_k\coloneqq\frac{D_k}{B_k}=\frac k{\lambda_k^2}\ge1
\end{equation}
by~\eqref{eq:lambda-properties}. The factor~$\rho_k/F$ is chosen such that the scaled ages of all restarts of a round except the last nine sum to at most~$4$, as we show in~\Cref{sec:choices}. The restart penalty is~$z=\beta^{-2}=1/(16q^2)$ when the round starts.
A restart at time~$t$, even of an empty child, replaces~$z$ by
\begin{equation}\label{eq:penalty}
    z'\coloneqq z\left(1+\frac{w(t)}z\right)^{1/64}\,.
\end{equation}
When scale~$k$ is on top at time $t$, the threshold is
\begin{equation}\label{eq:threshold}
    h(t)\coloneqq k\cdot\min\left\{1,\,\max\left\{w(t),\,\log_\beta\left(1+\frac{w(t)}z\right)\right\}\right\}\,.
\end{equation}

Each part of this rule has its own role. The minimum keeps the threshold at most~$k$, which bounds the number of jobs that a single restart or a closure moves down. The term~$w(t)$ guarantees the full threshold~$k$ from scaled age~$1$ on, whatever the restarts, and we use it to count the cap hits in~\Cref{sec:caps}. The logarithm makes the threshold rise quickly at first and thus gives more sharing in short rounds.
Without restarts we have~$h(t)=k$ from scaled age~$1/\beta$ on, since then~$w(t)/z\ge\beta$. The base~$\beta=4q$ grows with the round number because a scale can have many rounds in a phase. In~\Cref{sec:time} we will discard the beginning of each round, where the threshold may still be low. The time that we discard in the~$q$th round increases with its initial penalty~$1/\beta^2=1/(16q^2)$, and these penalties sum to at most~$1/8$ over all rounds. Restarts increase~$z$ and can lower the threshold. We explain the update~\eqref{eq:penalty} in~\Cref{sec:choices}.

\subsection{Feasibility}\label{sec:properties-proof}

With the threshold, the description of Capped Round Robin is complete, and we can verify that it is a valid algorithm. To prove that the schedule finishes, we also need to bound how often the threshold causes a switch between the child and its parent. While the round, the restart penalty, and the top group size~$0<c(t)\le k$ stay fixed, the threshold~\eqref{eq:threshold} increases with the age until it reaches~$k$. Hence the only possible switch is from child to parent. Such a switch can occur only at scaled age~$\min\{c(t)/k,z(\beta^{c(t)/k}-1)\}$, the first scaled age at which one of the two terms in~\eqref{eq:threshold} reaches~$c(t)/k$. An empty child gives way to its parent, and a child of size greater than~$k$ always runs.

\begin{lemma}\label{lem:feasible}
Let the parameters~$\lambda_k$ satisfy~\eqref{eq:lambda-properties} and depend only on~$k$ and on information that the algorithm is given in advance. Then Capped Round Robin is deterministic and nonclairvoyant, and it produces a feasible schedule.
\end{lemma}

\begin{proof}
The algorithm knows the parameters~$\lambda_k$ and observes releases and completions as they occur. The bounds in~\eqref{eq:parameters}, the switching times, and~$\lb(t)$ depend only on these parameters and on the releases, completions, and processing so far. Hence the algorithm is deterministic and nonclairvoyant.

There are finitely many phases by~\eqref{eq:phase-values}, and each has finitely many events. Indeed, there are finitely many releases and completions, and only scales with~$M_{k/2}\le n$ can occur above the bottom. Each job is inserted at most once in the phase and moves only down, so there are finitely many moves. Each round starts with an insertion and each restart requires~$D_k>0$ processing of its parent, while the total processing is at most~$\sum_jp_j$. Thus there are finitely many rounds and restarts. As long as no event of these kinds occurs, the threshold can cause at most one switch, as argued above. Hence the schedule is defined at all times. Since the machine is busy whenever a job is active, all jobs finish by~$\max_j r_j+\sum_jp_j$.
\end{proof}

\subsection{Returns and Sharing}\label{sec:choices}

We now show that the update~\eqref{eq:penalty} of the restart penalty reconciles the two goals of the threshold. All restarts of a round together return only~$O(k)$ jobs to the parent, and still the threshold rises fast enough to guarantee the sharing that we need in~\Cref{sec:analysis}.

Consider the~$q$th round at scale~$k>1$ with its scaled age~$w(t)$ from~\eqref{eq:scaled-age}. Recall that the logarithm in the threshold has base~$\beta=4q$ and that the restart penalty starts at~$\beta^{-2}$. To see why a restart updates the penalty by~\eqref{eq:penalty}, consider a restart at time~$s$, and let~$z$ and~$z'=z(1+w(s)/z)^{1/64}$ be the penalty before and after it. The parent runs just before the restart and arrivals enter afterwards. Hence the restart returns at most as many jobs as the threshold allowed just before it. By~\eqref{eq:threshold}, these are at most~$k(w(s)+\log_\beta(1+w(s)/z))$ jobs, since the maximum of the two terms is at most their sum. The update is chosen such that
\begin{equation}\label{eq:restart-threshold}
    \log_\beta\left(1+\frac{w(s)}z\right)=64\log_\beta\frac{z'}z\qquad\text{and}\qquad z'-z\le\frac{w(s)}{64}\,,
\end{equation}
where the inequality on the right follows from Bernoulli's inequality~$(1+w(s)/z)^{1/64}\le1+w(s)/(64z)$. When we sum the identity on the left over the restarts of the round, its right-hand side telescopes. The logarithms thus sum to~$64$ times the logarithm of the factor by which the penalty has grown. By the inequality on the right, the penalty grows in total by at most~$1/64$ of the sum of the scaled ages of the restarts. Hence the sum of the scaled ages controls both the returns and the penalty.

It remains to bound the sum of the scaled ages. Every restart requires~$D_k$ units of parent processing, and the parent runs only its original jobs. Hence~\Cref{lem:future} for scale~$k/2$ bounds the number of restarts after a time~$u$ of the round in terms of the number~$a^\sigma(u)$ of active jobs at time~$u$ in the optimal schedule~$\sigma$ fixed in~\Cref{sec:srpt-comparison}. Even if~$a^\sigma(u)=0$, this bound still allows up to nine restarts. For a time~$t$ in the round, we therefore set aside the last nine restarts up to time~$t$. Integrating the bound over~$u$, we will see that the scaled ages of all earlier restarts sum to at most~$\frac4F\int_{\start(k)}^ta^\sigma(u)\,du$. The penalty after these restarts is then at most
\begin{equation}\label{eq:budget}
    b(t)\coloneqq\frac1{\beta^2}+\frac1{16F}\int_{\start(k)}^t a^\sigma(u)\,du\,.
\end{equation}
The last nine restarts increase the penalty further and thus lower the logarithm in the threshold, but they preserve at least a fraction~$6/7$ of it. The values of~$b(t)$ at the ends of all rounds at scale~$k$ in the phase sum to at most~$3/16$, since the initial penalties sum to at most~$1/8$, the rounds are disjoint, and~$\sigma$ has total flow time at most~$F$. This will allow us to discard the beginning of each round in~\Cref{sec:time} and keep most of the running time.

\begin{lemma}\label{lem:eligible}
Consider the~$q$th round at scale~$k>1$ of a regular phase with value~$F$ and end~$T$, and let~$\beta=4q$. Let~$a^\sigma(u)$ be the number of active jobs at time~$u$ in the fixed optimal schedule~$\sigma$ for~$I_T$, and let~$w(t)$ be the scaled age from~\eqref{eq:scaled-age} and~$b(t)$ the quantity from~\eqref{eq:budget}. If scale~$k$ runs at a time~$t$ in this round, then the number~$r(t)$ of running jobs satisfies
\begin{equation*}
    r(t)\ge\frac67 k \min\left\{1,\log_\beta\left(1+\frac{w(t)}{b(t)}\right)\right\}\,.
\end{equation*}
Moreover, at most~$141k$ jobs return to the parent at the restarts of the round.
\end{lemma}

\begin{proof}
We first bound the number of restarts during the round, before deriving the bounds on the number of running jobs and the number of returning jobs. Let~$t$ be any time in the round, whether or not scale~$k$ runs at time~$t$.

\emph{The number of restarts.}
For~$\start(k)<u<t$, let~$\nu(u)$ count the restarts of the round in~$(u,t]$. During the round, the parent at scale~$k/2$ runs only its original jobs, which were in the parent when the round started. Those that it runs after time~$u$ are therefore active at time~$u$, so~\Cref{lem:future} for scale~$k/2$ bounds its processing after time~$u$ in this round by~$2D_{k/2}+B_{k/2}a^\sigma(u)$. Each restart resets the counter~$\proc(k)$ of the parent processing, so every restart after time~$u$ except possibly the first requires~$D_k$ units of parent processing after time~$u$. Hence
\begin{equation}\label{eq:restarts}
    \nu(u)\le 1+\frac{2D_{k/2}+B_{k/2}a^\sigma(u)}{D_k}
    \le 9+\frac{4a^\sigma(u)}{\rho_k}\,.
\end{equation}
The second inequality holds since~$D_{k/2}\le4D_k$ and~$B_{k/2}\le4B_k$ by~\eqref{eq:doubling}, and since~$\rho_k=D_k/B_k$.

We call all but the last nine restarts of the round up to time~$t$ \emph{early}. If there are at most nine, then none of them is early. Let~$s_i$ be the time of restart~$i$ and~$w_i\coloneqq w(s_i)$ its scaled age. At time~$u$ exactly~$(\nu(u)-9)^+$ early restarts are still to come. Early restart~$i$ is among them for~$s_i-\start(k)$ time units. Integrating over~$u$ therefore gives
\begin{equation}\label{eq:linear}
    \sum_{i\text{ early}}w_i=\frac{\rho_k}F\sum_{i\text{ early}}\bigl(s_i-\start(k)\bigr)=\frac{\rho_k}F\int_{\start(k)}^t\bigl(\nu(u)-9\bigr)^+\,du\le\frac4F\int_{\start(k)}^ta^\sigma(u)\,du\,,
\end{equation}
using \eqref{eq:restarts} for the last step.

\emph{The number of running jobs.}
Let~$z_0$ be the penalty after the early restarts, which is~$\beta^{-2}$ if there are none. By~\eqref{eq:restart-threshold} and~\eqref{eq:linear} we have~$z_0\le\beta^{-2}+\frac1{64}\sum_{i\text{ early}}w_i\le b(t)$. Consider one of the last nine restarts, at scaled age~$w_i\le w(t)$, and let it replace~$z$ by~$z'\ge z$. Since~$1+w(t)/z\le(z'/z)(1+w(t)/z')$, this lowers~$\log_\beta(1+w(t)/z)$ by at most~$\log_\beta(z'/z)$, and by~\eqref{eq:restart-threshold}
\begin{equation*}
    \log_\beta\frac{z'}z=\frac1{64}\log_\beta\left(1+\frac{w_i}z\right)\le\frac1{64}\log_\beta\left(1+\frac{w(t)}z\right)\,.
\end{equation*}
Each of the last nine restarts therefore preserves at least a fraction~$63/64$ of the logarithm. Together, these at most nine restarts preserve at least a fraction~$(63/64)^9\ge1-9/64\ge6/7$ of~$\log_\beta(1+w(t)/z_0)\ge\log_\beta(1+w(t)/b(t))$. Thus the penalty~$z$ at time~$t$ satisfies~$\log_\beta(1+w(t)/z)\ge\frac67\log_\beta(1+w(t)/b(t))$. When scale~$k$ runs on top, we have~$r(t)=c(t)>h(t)\ge k\min\{1,\log_\beta(1+w(t)/z)\}$ by~\eqref{eq:threshold}, which proves the claimed bound on~$r(t)$. When it runs as a parent,~$r(t)>M_k/2\ge k$ by the closure rule.

\emph{The number of returns.}
We may assume that the round has a restart. Now let~$t$ be the time of its last restart, so that the early restarts are all but the last nine restarts of the round. Since~$\beta\ge4$, we have~$z_0\le b(t)\le1/16+1/16<1$ by~\eqref{eq:horizon}. The parent runs just before a restart, so the size of the child is at most the threshold, and arrivals enter afterwards. By~\eqref{eq:threshold}, early restart~$i$ therefore returns at most~$k(w_i+\log_\beta(1+w_i/z))$ jobs, where~$z$ is the penalty before it. We have~$\sum_{i\text{ early}}w_i\le4$ by~\eqref{eq:linear} and~\eqref{eq:horizon}, and by~\eqref{eq:restart-threshold} the logarithms of the early restarts, which are the first restarts of the round, telescope to~$64\log_\beta(z_0/\beta^{-2})$. Since~$z_0<1$, we have~$\log_\beta(\beta^2z_0)<2$, so the early restarts return at most~$4k+64k\log_\beta(\beta^2z_0)\le132k$ jobs in total. The last nine restarts return at most~$k$ jobs each, since the threshold never exceeds~$k$. Together at most~$132k+9k=141k$ jobs return.
\end{proof}

\subsection{Counting Moves}\label{sec:caps}

In a round at scale~$k>1$, jobs move down to scale~$k/2$ at the restarts, at cap hits, and at the closure. \Cref{lem:eligible} bounds the returns at the restarts. We now count the cap hits. For this we need only the term~$w(t)$ in~\eqref{eq:threshold}, the scaled age of the round. When scale~$k$ runs on top at time~$t$, the number~$r(t)$ of running jobs exceeds~$h(t)\ge k\min\{1,w(t)\}$. When it runs as a parent, we have~$r(t)>M_k/2\ge k$ by the closure rule. Whenever scale~$k$ runs, we thus have
\begin{equation}\label{eq:power}
    r(t)\ge k\min\{1,w(t)\}\,.
\end{equation}
The idea is to count only the first~$B_k/4$ units of processing that each job hitting the cap receives at scale~$k$. While it receives these units, the job will still receive at least~$B_k/4$ more at this scale. Hence~\Cref{lem:future} bounds how many jobs can receive such processing at the same time. The more jobs share the machine, the smaller is the rate at which each of them receives it.

\begin{lemma}\label{lem:caps}
In every round at scale~$k>1$ of a regular phase, there are at most~$84k$ cap hits at scale~$k$.
\end{lemma}

\begin{proof}
For each job that hits the cap in the round, mark the first~$B_k/4$ units of processing that it receives at this scale. Each such job enters the group only once in the phase, with at most~$B_k/2$ processing by~\Cref{lem:entry}, and it leaves with~$B_k$. While a job receives marked processing, it will therefore still receive at least~$B_k/4$ more at this scale. Let~$\sigma$ be the fixed optimal schedule for~$I_T$, where~$T$ is the end of the phase, and let~$a^\sigma(t)$ be its number of active jobs at time~$t$. By~\Cref{lem:future}, at most~$(2D_k+B_ka^\sigma(t))/(B_k/4)$ jobs that are active at a time~$t$ in the round can still receive this much at scale~$k$. Hence at most this many jobs receive marked processing at time~$t$, each at rate~$1/r(t)$, where~$r(t)$ is the number of running jobs. The total rate of marked processing is thus at most
\begin{equation*}
    \frac1{r(t)}\cdot\frac{2D_k+B_ka^\sigma(t)}{B_k/4}=\frac{8\rho_k+4a^\sigma(t)}{r(t)}\,,
\end{equation*}
where~$\rho_k=D_k/B_k=k/\lambda_k^2$. Recall that~$B_k=F\lambda_k/k^2$ by~\eqref{eq:parameters}, where~$F$ is the phase value.

It remains to integrate this rate over the times at which scale~$k$ runs in this round. We split the round at the ages~$kB_k=F\lambda_k/k$ and~$F/\rho_k$, at which the scaled age~$w(t)=(\rho_k/F)(t-\start(k))$ equals~$1/\lambda_k\le1$ and~$1$, respectively. If the round ends earlier, this only removes some of the following terms. Before the first age we bound the rate by one, which gives at most~$kB_k$ marked units. After it~$r(t)\ge k/\lambda_k$ by~\eqref{eq:power}, and after the second age we have~$r(t)\ge k$. For the term~$4a^\sigma(t)$ we use the bound~$k/\lambda_k$ from the first age on, and the integral of~$a^\sigma(t)$ is at most~$F$ by~\eqref{eq:horizon}. For the term~$8\rho_k$ we use the bound~$k/\lambda_k$ only between the two ages, which are at most~$F/\rho_k$ apart, and the bound~$k$ afterwards. If~$C$ jobs hit the cap and scale~$k$ runs for~$Y$ time units in this round, then altogether
\begin{equation*}
    C\frac{B_k}4\le kB_k+\frac{4\lambda_k}kF+\frac{8\rho_k\lambda_k}k\cdot\frac F{\rho_k}+\frac{8\rho_k}kY
    =13kB_k+\frac{8Y}{\lambda_k^2}\,,
\end{equation*}
where we used~$F\lambda_k/k=kB_k$ and~$\rho_k/k=1/\lambda_k^2$. We have~$Y\le F$ since the total processing is at most~$F$ by~\eqref{eq:horizon}, and~$Y\le nB_k$ since each job receives at most~$B_k$ units of processing at scale~$k$. Hence~$8Y/\lambda_k^2\le8kB_k$ by~\eqref{eq:lambda-caps}. Thus~$CB_k/4\le21kB_k$, and~$C\le84k$.
\end{proof}

It remains to bound the moves at the closure. Together with the bounds on the returns (\Cref{lem:eligible}) and on the cap hits, this bounds the total number of moves in a round.

\begin{lemma}\label{lem:moves}
In every round at scale~$k>1$ of a regular phase, at most~$226k<M_{k/2}/4$ jobs move down to scale~$k/2$.
\end{lemma}

\begin{proof}
If the round ends with a closure, the child has at most~$k$ jobs to move. Indeed, the parent must have run just before, since only processing can reduce the number of its original jobs, and new arrivals enter afterwards. Hence the size of the child was at most the threshold, which never exceeds~$k$. By~\Cref{lem:eligible,lem:caps}, the round therefore has at most~$(141+84+1)k=226k$ moves, while~$M_{k/2}/4=2^{13}k$ since~$M_{k/2}=2^{15}k$.
\end{proof}

\subsection{Group Sizes}\label{sec:properties}

The bound on the moves also bounds the sizes of the groups, and with them the number of active jobs while a given scale runs.

\begin{lemma}\label{lem:sizes}
In every round at scale~$k>1$ of a regular phase, the parent has at most~$\frac54M_{k/2}$ jobs throughout the round. If the round ends with a closure, then right after it, before new arrivals are inserted, the parent has at most~$\frac34M_{k/2}$ jobs. The top group always has fewer jobs than its capacity.
\end{lemma}

\begin{proof}
The parent starts with~$M_{k/2}$ original jobs and receives no insertions during the round. By~\Cref{lem:moves}, at most~$M_{k/2}/4$ jobs move into it, including those at the closure. This gives the first bound. At the closure at most~$M_{k/2}/2$ original jobs are left, which gives the second.

A top group opens empty and grows only by insertions, since there is no group above it. An insertion that fills it opens a child, so it is no longer the top group. When that child closes, the group is on top again with at most three quarters of its capacity, before new arrivals are inserted.
\end{proof}

Every group below the top is the parent in an open round, and the top group is below its capacity. Hence a regular phase satisfies the following \emph{size bound}.
\begin{equation}\tag{S}\label{eq:size-bound}
    \text{Every group of scale~$k$ has at most~$\tfrac54M_k$ jobs at all times.}
\end{equation}
If scale~$k$ runs at time~$t$, then the top scale is~$k$ or~$2k$, and summing the size bounds down the stack gives
\begin{equation}\label{eq:active}
    a(t)\le \sum_{i=1,2,4,\ldots,2k}\frac54 M_i<5M_k=5M_1k\,.
\end{equation}
Thus, the algorithm accumulates flow time at rate~$O(k)$ while scale~$k$ runs.

\subsection{Every Phase Is Regular}\label{sec:transfer}

So far we assumed the two start conditions. We now verify them for each phase, using what we have shown about its predecessor. A rebuild carries jobs over from the preceding phase, and the size bound~\eqref{eq:size-bound} controls where they land. A survivor can move up the stack, but by at most one scale. This is harmless, because the new phase value is~$16$ times the old one, whereas one scale up both processing bounds shrink by at most a factor of four. A survivor thus finds a cap and a restart bound that are at least four times the old ones, which leaves enough room for both start conditions.

\begin{lemma}\label{lem:phases}
Every phase is regular.
\end{lemma}

\begin{proof}
We use induction over the phases. Let~$t_0$ be the start of a phase of value~$F$, and fix one of its references~$(T,\sigma)$, a scale~$k>1$ that is present at time~$t_0$, and a cutoff~$\theta\ge B_k$. Here~$(T,\sigma)$ is an arbitrary reference, not necessarily the one fixed in~\Cref{sec:srpt-comparison}. The arrivals at time~$t_0$ have received no processing, and they add at least as much to~$R^\sigma_\theta$ as to~$R_{k,\theta}$. For both start conditions it therefore suffices to consider the survivors. If no survivor is at scale~$k$ or above, then~$\Delta_{k,\theta}(t_0)\le0$. We may thus assume that there is one.

\emph{The first phase.} Recall that the initialization gave each of the~$\ell$ initial jobs~$\delta$ units of processing and that~$F=16\lb(t_0)=8\ell(\ell+1)\delta$. The groups below scale~$k$ fill first, and their capacities add up to~$M_1(k-1)$. A survivor at scale~$k$ or above therefore requires~$\ell\ge M_1(k-1)\ge k$ initial jobs. Since~$\lambda_k\ge1$, we obtain~$B_k\ge F/k^2=8\ell(\ell+1)\delta/k^2\ge8\delta$, and each survivor has received only~$\delta$ units of processing. This gives~\eqref{eq:start-entry}. Moreover,~$\delta\le B_k\le\theta$, so all our processing so far went into the first~$\theta$ units of the jobs. The machine has been busy since the first release, so the schedule~$\sigma$ cannot have processed more in total by time~$t_0$. Its remaining work up to~$\theta$ is therefore at least ours, that is,~$\Delta_{1,\theta}(t_0)\le0$. Since~$A_{\ge k}(t_0)\subseteq A(t_0)$, we obtain~$\Delta_{k,\theta}(t_0)\le\Delta_{1,\theta}(t_0)\le0$.

\emph{A later phase.} Suppose that the preceding phase is regular. Then the results of~\Cref{sec:processing} and of~\Cref{sec:choices,sec:caps,sec:properties} hold for it, and~$(T,\sigma)$ is also one of its references. We first show that a job moves up by at most one scale in the rebuild. Just before the rebuild, the groups below scale~$k/2$ contained at most
\begin{equation*}
    \frac54 M_1\Bigl(\frac k2-1\Bigr)<M_1(k-1)
\end{equation*}
jobs by the size bound~\eqref{eq:size-bound} for the preceding phase. Rebuilding from bottom to top places all these jobs among the first~$M_1(k-1)$ reinsertions, which fill the groups below scale~$k$. Thus every survivor reinserted at scale~$k$ or higher came from scale~$k/2$ or higher.

Next we compare the processing bounds. Write~$B'_i$ and~$D'_i$ for the bounds of the preceding phase at scale~$i$. By~\eqref{eq:doubling}, halving the scale increases each bound by at most a factor of four, whereas the new phase value is~$16$ times the old one. Thus
\begin{equation}\label{eq:previous}
    B'_{k/2}\le\frac{B_k}4\qquad\text{and}\qquad D'_{k/2}\le\frac{D_k}4\,.
\end{equation}
Each survivor from scale~$k/2$ or higher has therefore received at most~$B'_{k/2}\le B_k/4$ processing. For a job from a group above the bottom this follows from~\Cref{lem:entry} and the cap rule, even if it just reached its cap. For a job from the bottom group it follows from~\eqref{eq:observed}, since~$B'_1$ is the old phase value. This gives~\eqref{eq:start-entry}.

For~\eqref{eq:start-gap}, recall that every survivor in the new~$A_{\ge k}$ came from the old~$A_{\ge k/2}$. In particular, scale~$k/2$ was present just before the rebuild. The schedule~$\sigma$ is the same before and after the rebuild, and the attained processing in both schedules changes continuously. A job that completes at time~$t_0$ contributes nothing to~$R_{k,\theta}$, and the arrivals at time~$t_0$ do not increase the gap. Hence~$\Delta_{k,\theta}(t_0)$ is at most the limit of the gap~$\Delta_{k/2,\theta}(s)$ of the old scale~$k/2$ as~$s<t_0$ tends to~$t_0$. Since~$\theta\ge B_k\ge B'_{k/2}$, \Cref{lem:gap} for the preceding phase and~\eqref{eq:previous} bound this limit by~$2D'_{k/2}\le D_k/2$. This is why~\Cref{lem:gap} considers all cutoffs~$\theta\ge B_k$. The cutoff that we need in the new phase exceeds the old bound~$B'_{k/2}$.
\end{proof}

Consequently, \Cref{lem:entry,lem:gap,lem:future,lem:eligible,lem:caps,lem:moves,lem:sizes}, the size bound~\eqref{eq:size-bound}, and the bound~\eqref{eq:active} hold in every phase.

\section{Bounding Total Flow Time}\label{sec:analysis}

We now combine the bound on future processing from~\Cref{sec:processing} with the group sizes and the sharing guarantee from~\Cref{sec:count} to prove~\Cref{thm:intro-main}. The initialization costs at most~$2\opt$. By~\eqref{eq:phase-values}, it therefore suffices to bound the flow time that we accumulate in each phase of value~$F$ by~$O(n^{\sqrt2-1}F)$. We call the flow time that we accumulate in the phase while scale~$k$ runs the \emph{cost} of this scale. Within a phase, exactly one scale runs whenever a job is active, so these costs sum to the flow time of the phase.

We first derive the bound that the caps alone give.\label{sec:squares} Fix a phase of value~$F$. By~\eqref{eq:active}, fewer than~$5M_1k$ jobs are active while scale~$k$ runs. Given this, we can carry out, scale by scale, the calculation sketched at the end of~\Cref{sec:warmup}. Each job visits scale~$k>1$ at most once and receives at most~$B_k$ processing there. The scale therefore runs for at most~$nB_k$ time units, and its cost is at most
\begin{equation*}
    5M_1 k\cdot n B_k=5M_1\frac{nF\lambda_k}{k}\le 5M_1\frac{nF}{\sqrt k}\,,
\end{equation*}
since~$\lambda_k\le\sqrt k$ by~\eqref{eq:lambda-properties}. We now split the scales at a value~$K$ that we choose below. Summing this bound over the scales~$k>K$, which are powers of two, gives~$O(nF/\sqrt K)$. At all scales~$k\le K$ together we pay~$O(KF)$, since fewer than~$5M_1K$ jobs are active while such a scale runs and the phase has at most~$F$ units of busy time. Taking~$K=n^{2/3}$ balances the two terms and gives~$O(n^{2/3}F)$ per phase and thus only a competitive ratio of~$O(n^{2/3})$.

For the large scales, this calculation counts the full cap for every job. But whenever scale~$k$ runs at a time~$t$, the jobs in~$A(t)$ together receive at most~$2D_k+B_ka^\sigma(t)$ more processing at this scale in the phase by~\Cref{lem:future}, where~$a^\sigma(t)$ is the number of active jobs at time~$t$ in an optimal schedule~$\sigma$ for the instance~$I_T$ at the end~$T$ of the phase. Since~$D_k\le kB_k$ and~$n\ge M_{k/2}=2^{15}k$, this is at most~$(2^{-14}+a^\sigma(t)/n)nB_k$ and thus much less than~$nB_k$ when~$a^\sigma(t)$ is small compared with~$n$. To exploit this, we return to the charging argument~\ref{tool:charging} of~\Cref{sec:warmup}.

\subsection{Time Spent at One Scale}\label{sec:time}

As in~\Cref{sec:srpt-comparison}, fix a phase of value~$F$ with end~$T$ and an optimal schedule~$\sigma$ for~$I_T$, and let~$a^\sigma(t)$ be the number of active jobs at time~$t$ in~$\sigma$. Suppose that scale~$k>1$ runs for~$\tau F>0$ time units in this phase. Then~$\tau\le1$ by~\eqref{eq:horizon}, and by~\eqref{eq:active} the scale costs~$O(XF)$, where~$X\coloneqq k\tau$. Thus~$X$ bounds the cost of scale~$k$ in units of~$F$ up to a constant factor, and our goal is to bound it in terms of~$\lambda\coloneqq\lambda_k$ and~$V\coloneqq n/k$. As before, we assume only~\eqref{eq:lambda-properties} for the parameters~$\lambda_k$, so the results of this subsection hold for both choices of~$\lambda_k$ in~\Cref{sec:combining,sec:known-active}. Scale~$k$ opens only after its parent at scale~$k/2$ has filled, so~$n\ge M_{k/2}=M_1k/2$ and thus~$V\ge M_1/2=2^{15}$. We write~$\lesssim$ and~$\gtrsim$ for inequalities up to absolute constant factors.

The reason why a large scale cannot run for long is the following. By~\Cref{lem:charging}, the number of running jobs, integrated over a set~$W$ of running times, is at most~$2n$ times a bound on the future processing in~$W$. Thus, if this bound is small, a long running time and a large number of running jobs exclude each other. Two kinds of times do not fit this picture, and we exclude them from~$W$. At the beginning of a round the threshold may still be low, so, unlike under the median rule, few of the active jobs may be running. At times with large~$a^\sigma(t)$, the bound on future processing is weak. We show that together these times make up at most half of the running time. On the rest,~\Cref{lem:eligible} bounds the number of running jobs from below, and~\Cref{lem:future} bounds the future processing.

\begin{lemma}\label{lem:time}
Suppose that scale~$k>1$ runs for~$\tau F>0$ time units in a phase of value~$F$. Then~$X=k\tau$, $V=n/k$, and~$\lambda=\lambda_k$ satisfy
\begin{equation*}
    X\min\left\{1,\log_V\left(1+\frac X{\lambda^2}\right)\right\}\lesssim V\left(\frac1\lambda+\frac\lambda X\right)\,.
\end{equation*}
\end{lemma}

\begin{proof}
We discard two kinds of times and apply~\Cref{lem:charging} to the remaining running times.

\emph{The beginnings of rounds.} We first bound the number of rounds at scale~$k$ in the phase. Each round starts when an insertion fills its parent. When this parent last became the top group, it either opened empty or had at most~$3M_{k/2}/4$ jobs right after the closure of its child by~\Cref{lem:sizes}. While on top it grew only by insertions. Thus each round requires at least~$M_{k/2}/4$ insertions, and no insertion counts towards two rounds. Each job is inserted at most once in the phase, so the number of rounds is at most~$4n/M_{k/2}=8V/M_1\le V/8$, where~$M_1=2^{16}$. In particular,~$4\le\beta=4q\le V$ in the~$q$th round.

Let~$\sigma$ be the fixed optimal schedule for~$I_T$, where~$T$ is the end of the phase, and let~$a^\sigma(t)$ be its number of active jobs at time~$t$. Let~$Q$ be the flow time that~$\sigma$ accumulates during the~$q$th round at scale~$k$. Discard the times of that round with age below~$\tau(Q/16+F/\beta^2)$. The rounds at scale~$k$ are disjoint, so the values~$Q$ sum to at most~$F$ by~\eqref{eq:horizon}. Since~$\sum_{q\ge1}(4q)^{-2}\le1/8$, we discard at most~$\tau F/16+\tau F/8\le\tau F/4$ in total. The scaled age~$w(t)$ is~$\rho_k/F$ times the age, where~$\rho_k=D_k/B_k$, and~$b(t)\le1/\beta^2+Q/(16F)$ by its definition~\eqref{eq:budget}. At the remaining times~$t$ of the round we therefore have
\begin{equation*}
    w(t)\ge\rho_k\tau\left(\frac1{\beta^2}+\frac Q{16F}\right)\ge\rho_k\tau b(t)\,,
\end{equation*}
so~\Cref{lem:eligible} gives~$r(t)\ge\frac67 k \min\{1,\log_V(1+\rho_k\tau)\}$ for the number~$r(t)$ of running jobs whenever scale~$k$ runs at such a time~$t$. Here we replaced the base~$\beta$ by~$V$, which can only lower the logarithm since~$\beta\le V$.

\emph{Many active jobs in the optimal schedule.} Also discard the times with~$a^\sigma(t)>4/\tau$. Since~$a^\sigma(t)$ integrates to at most~$F$ by~\eqref{eq:horizon}, their total length is again at most~$\tau F/4$. The remaining running times of scale~$k$ form a set~$W$ of length at least~$\tau F/2$. It is a finite union of intervals, since there are finitely many events and~$a^\sigma(t)$ changes only at releases and completions. At each time~$t\in W$ we run RR on a nonempty subset of~$A(t)$. All processing in~$W$ is at scale~$k$, so the jobs in~$A(t)$ can receive at most~$2D_k+4B_k/\tau$ more processing in~$W$ by~\Cref{lem:future}, since $a^\sigma(t) \leq 4/\tau$.

\emph{Charging.} The lower bound on~$r(t)$ and~\Cref{lem:charging} with~$U=2D_k+4B_k/\tau$ give
\begin{equation}\label{eq:duration}
    \frac{\tau F}2\cdot\frac67 k \min\{1,\log_V(1+\rho_k\tau)\}\le\int_W r(t)\,dt\le 2n\left(2D_k+\frac{4B_k}{\tau}\right)\,.
\end{equation}
Divide by~$F$ and substitute~$X=k\tau$. By~\eqref{eq:parameters} we have~$\rho_k\tau=X/\lambda^2$, $nD_k/F=V/\lambda$, and~$nB_k/(\tau F)=V\lambda/X$. The left-hand side becomes~$\frac37X\min\{1,\log_V(1+X/\lambda^2)\}$ and the right-hand side~$4V/\lambda+8V\lambda/X$, which proves the lemma.
\end{proof}

The two terms on the right-hand side of the bound in~\Cref{lem:time} come from~$D_k$ and from~$B_ka^\sigma(t)$. They are equal at~$X=\lambda^2$. For~$X\ge\lambda^2$ the first one is at least as large, so we can drop the second one. For~$X<\lambda^2$ the second one is larger. In this case the minimum is the logarithm, since~$1+X/\lambda^2<2\le V$. By concavity,~$\log_2(1+x)\ge x$ for~$0\le x\le1$, so~$\log_V(1+X/\lambda^2)\ge X/(\lambda^2\log_2V)$. The lemma then gives~$X^2/(\lambda^2\log_2V)\lesssim V\lambda/X$, that is,~$X^3\lesssim\lambda^3V\log_2V$. Thus
\begin{align}
    X\min\left\{1,\log_V\left(1+\frac X{\lambda^2}\right)\right\}&\lesssim \frac V\lambda
        &&\text{if }X\ge\lambda^2\,,\label{eq:retained}\\
    X&\lesssim\lambda(V\log_2 V)^{1/3}
        &&\text{if }X<\lambda^2\,.\label{eq:two-costs}
\end{align}
Every scale~$k>1$ that runs in a phase satisfies one of these two bounds. Together with~$X\le k$, they are all that we use in the following about how long a large scale runs. It remains to choose the parameters~$\lambda_k$ and to sum the costs over the scales.

\subsection{Summing over the Scales}\label{sec:combining}

For unknown~$n$, we choose a single power~$\lambda_k=k^\gamma$ with a constant~$1/3\le\gamma<1/2$, which satisfies~\eqref{eq:lambda-properties}. To see how to choose~$\gamma$, we use~\eqref{eq:retained} and~\eqref{eq:two-costs} to bound~$X$, and thus the cost of a scale, in two extreme cases. Here constants may depend on~$\gamma$ and on the other quantities that we keep fixed. First consider a scale~$k$ that runs for a constant fraction of~$F$. Then~$X\in\Theta(k)$ and~$X/\lambda^2\in\Theta(k^{1-2\gamma})$, so~$X\ge\lambda^2$ for large~$k$. If~$k$ is at least a fixed positive power of~$n$, then~$\log_Vk\ge\log_nk$ is bounded from below by a positive constant, and so is the minimum in~\eqref{eq:retained}. We get~$k\in O(V/\lambda)=O(n/k^{1+\gamma})$, that is,~$X\in O(k)\subseteq O(n^{1/(2+\gamma)})$. At the other extreme, consider a scale~$k$ of order~$n$ and now allow any~$\tau>0$. Then~$V\in O(1)$. For large~$k$ this rules out the case~$X\ge\lambda^2$, since the left-hand side of~\eqref{eq:retained} would be~$\Omega(\lambda^2)$ and the right-hand side is~$O(1/\lambda)$. Hence~\eqref{eq:two-costs} applies and gives~$X\in O(\lambda)=O(n^\gamma)$. The first exponent~$1/(2+\gamma)$ decreases in~$\gamma$ and the second exponent~$\gamma$ increases, so the larger of the two is smallest when they are equal. This gives~$\gamma^2+2\gamma=1$ and thus~$\gamma=\sqrt2-1$.

\begin{theorem}\label{thm:main}
Capped Round Robin with~$\lambda_k=k^\gamma$, where~$\gamma=\sqrt2-1$, is deterministic, nonclairvoyant, and~$O(n^{\sqrt2-1})$-competitive for minimizing the total flow time on a single machine. 
\end{theorem}

\begin{proof}
Since~$1/3<\gamma<1/2$, we have~$1\le\lambda_k\le\sqrt k$,~$\lambda_{2k}=2^\gamma\lambda_k$, and~$k\le\lambda_k^3$, so the parameters satisfy~\eqref{eq:lambda-properties}. Thus the algorithm is deterministic, nonclairvoyant, and feasible by~\Cref{lem:feasible}. Put~$R\coloneqq n^\gamma$. In each phase, all scales~$k\le R$ together cost~$O(RF)$ by~\eqref{eq:active} and~\eqref{eq:horizon}. Fix a larger scale~$k$ that runs in the phase, say for~$\tau F$ time units. As in~\Cref{lem:time}, let~$X=k\tau$,~$V=n/k$, and~$\lambda=\lambda_k$, so that the scale costs~$O(XF)$ by~\eqref{eq:active}.

\emph{Case~$X\ge\lambda^2$.} Here~$X/\lambda^2=\rho_k\tau$ with~$\rho_k=k^{1-2\gamma}$ and~$\tau\le1$. Since~$k>R=n^\gamma$, we have~$V\le n\le k^{1/\gamma}$ and thus~$\log_Vk\ge\gamma$. Bernoulli's inequality~$(1+\rho_k)^\tau\le1+\rho_k\tau$ gives
\begin{equation*}
    \log_V(1+\rho_k\tau)\ge\tau\log_V(1+\rho_k)\ge\tau\log_V(k^{1-2\gamma})\ge\gamma(1-2\gamma)\tau\gtrsim\frac Xk\,.
\end{equation*}
Since~$X\le k$, the minimum in~\eqref{eq:retained} is also~$\gtrsim X/k$, and we get~$X^2\lesssim kV/\lambda=n/k^\gamma$.

\emph{Case~$X<\lambda^2$.} Let~$\eta\coloneqq\frac12(\gamma-\frac13)>0$. We use~\eqref{eq:two-costs} and~$\log_2 V\lesssim V^{3\eta}$ to get~$X\lesssim k^\gamma V^{1/3+\eta}=n^\gamma(k/n)^\eta$, where the equality holds since~$1/3+\eta=\gamma-\eta$.

On the interval~$[R,n]$, the bound~$\sqrt{n/k^\gamma}$ is largest at~$k=R$, and~$n^\gamma(k/n)^\eta$ is largest at~$k=n$. Both maxima equal~$R=n^\gamma$, the first because~$R^{2+\gamma}=n$. In either case,~$X$ is at most a constant times the sum of the two bounds, that is,
\begin{equation*}
    X\lesssim\sqrt{\frac{n}{k^\gamma}}+n^\gamma\left(\frac kn\right)^{\eta}
    =R\left(\left(\frac Rk\right)^{\gamma/2}
    +\left(\frac kn\right)^{\eta}\right)\,.
\end{equation*}
As~$k$ doubles, the first term in the parentheses on the right decreases and the second one increases, each by a constant factor. Since each of the terms is at most~$1$ for~$R<k\le n$, each of them sums to~$O(1)$ over these specific scales. No larger scale occurs since its parent would have to fill. Thus the scales~$k>R$ together also cost~$O(RF)$, like the scales up to $R$ considered earlier. Summing over the phases using~\eqref{eq:phase-values} and adding the initialization cost of at most~$2\opt$ proves the theorem.
\end{proof}

\section{A Known Bound on \texorpdfstring{$n$}{n}}\label{sec:knownn}

We now assume that the algorithm knows an upper bound~$N\ge n$ and prove~\Cref{thm:intro-knownn}. If~$\lambda_k$ depends only on~$k$, then~\eqref{eq:lambda-properties} holds for every~$n$ only if~$\lambda_k\ge k^{1/3}$ at all scales, so~$\lambda_k$ must grow without bound. Knowing~$N$ lets us rely on the alternative condition~$n\le k\lambda_k^2$ once~$k$ is sufficiently large. We can thus stop increasing~$\lambda_k$ once~$k$ reaches the target competitive ratio. Beyond that scale, the cost bounds decrease geometrically. We keep the threshold rule, the phase changes, and all other rules unchanged.

\subsection{Choice of the Processing Bounds}\label{sec:known-active}

We first bound the cost of a scale for any parameters that satisfy~\eqref{eq:lambda-properties} and then choose~$\lambda_k$. Fix a phase of value~$F$ and a scale~$k>1$ that runs in it for~$\tau F>0$ time units. As in~\Cref{lem:time}, write~$X=k\tau$,~$V=n/k$, and~$\lambda=\lambda_k$, so that the scale costs~$O(XF)$. Write~$\ell_N\coloneqq\log_2(2N)$. Then~$\ell_N\ge1$, and~$\log_2V\le\ell_N$ since~$V\le N/k$. For~$X\ge\lambda^2$ we use only~$\log_V(1+X/\lambda^2)\ge\log_V2=1/\log_2V\ge1/\ell_N$. The minimum in~\eqref{eq:retained} is thus at least~$1/\ell_N$, and we get~$X\lesssim V\ell_N/\lambda$. For~$X<\lambda^2$, \eqref{eq:two-costs} gives~$X\lesssim\lambda(V\ell_N)^{1/3}$. Since~$V\le N/k$, we have in either case
\begin{equation}\label{eq:known-cost}
    X\lesssim \frac{N\ell_N}{k\lambda}+\lambda\left(\frac{N\ell_N}{k}\right)^{1/3}\,.
\end{equation}

It remains to choose~$\lambda_k$. Let~$R$ now denote the competitive ratio we aim for. The scales~$k\le R$ together cost~$O(RF)$ for any choice that satisfies~\eqref{eq:lambda-properties}, since only~$O(R)$ jobs are active while they run and the phase has at most~$F$ units of busy time. At~$k=R$ we want both terms of~\eqref{eq:known-cost} to equal~$R$. For the first term this means~$N\ell_N=R^2\lambda$. The second term is then~$\lambda(R\lambda)^{1/3}$. Equating it to~$R$ gives~$\lambda^4=R^2$, that is,~$\lambda=\sqrt R$ and~$N\ell_N=R^{5/2}$. For fixed~$\lambda$ both terms decrease in~$k$, so above~$R$ we simply keep~$\lambda=\sqrt R$. Below~$R$ we take the largest value~$\lambda=\sqrt k$ that~\eqref{eq:lambda-properties} allows. Thus we set
\begin{equation*}
    \lambda_k\coloneqq\sqrt{\min\{k,R\}}\qquad\text{with}\qquad R\coloneqq(N\ell_N)^{2/5}\,.
\end{equation*}
We verify the three conditions in~\eqref{eq:lambda-properties}. Since~$R\ge1$, we have~$1\le\lambda_k\le\sqrt k$. Further, doubling~$k$ increases~$\min\{k,R\}$ by a factor of at most two, so~$\lambda_k\le\lambda_{2k}\le\sqrt2\lambda_k$. For the third condition, we have~$\lambda_k^3=k^{3/2}\ge k$ for~$k\le R$ and~$\lambda_k^3=R^{3/2}\ge k$ for~$R<k\le R^{3/2}$. At larger scales~$k\lambda_k^2=kR>R^{5/2}=N\ell_N\ge n$.

\subsection{Competitive Ratio}\label{sec:known-ratio}

\begin{theorem}\label{thm:knownn}
Given an upper bound~$N\ge n$, Capped Round Robin with~$\lambda_k=\sqrt{\min\{k,R\}}$, where~$R=(N\log_2(2N))^{2/5}$, is deterministic, nonclairvoyant, and~$O((N\log N)^{2/5})$-competitive for minimizing the total flow time on a single machine.
\end{theorem}

\begin{proof}
The parameters~$\lambda_k$ satisfy~\eqref{eq:lambda-properties}, as verified above, and depend only on~$k$ and the given bound~$N$. Hence~\Cref{lem:feasible} gives determinism, nonclairvoyance, and feasibility. Fix a phase of value~$F$, and recall that a scale~$k$ that runs for~$\tau F>0$ time units costs~$O(XF)$, where~$X=k\tau$. For~$k>R$ we have~$\lambda_k=\sqrt R$. Since~$N\ell_N=R^{5/2}$ with~$\ell_N=\log_2(2N)$, \eqref{eq:known-cost} gives
\begin{equation*}
    X\lesssim \frac{R^2}{k}+\sqrt R\left(\frac{R^{5/2}}k\right)^{1/3}
    =R\left(\frac Rk+\left(\frac Rk\right)^{1/3}\right)\,.
\end{equation*}
For~$k>R$ both terms in the parentheses on the right are at most~$1$, and each decreases by a constant factor as~$k$ doubles. Thus the scales~$k>R$ together cost~$O(RF)$, and so do the scales~$k\le R$ by~\eqref{eq:active} and~\eqref{eq:horizon}. Summing over the phases using~\eqref{eq:phase-values} and adding the initialization cost of at most~$2\opt$ shows that the algorithm is~$O(R)$-competitive. Since~$\ell_N\le2\log_2N$ for~$N\ge2$, this proves the theorem.
\end{proof}

\section{Lower Bounds}\label{sec:general-lower}

In this section, we prove \Cref{thm:lower-sqrt-two,thm:lower-two-fifths}, our improved lower bounds for deterministic nonclairvoyant algorithms. The common idea is to lead the algorithm into a state with many unfinished jobs in which an offline schedule has at most one, and to preserve this gap with a stream of small jobs. The two proofs differ in the rule that decides when jobs are released. If the number of jobs is unknown, we may also stop without the stream, as soon as the algorithm has accumulated enough flow time.
We first analyze the common construction, then prove \cref{thm:lower-two-fifths} for a known number of jobs, and finally prove \cref{thm:lower-sqrt-two}.

\subsection{The Two-Phase Construction}\label{sec:lower-highlevel}

Fix a deterministic nonclairvoyant algorithm. As in~\cite{MotwaniPT94}, our construction has two phases.

\paragraph{Phase~1.}
We release jobs one after another and observe the schedule of the algorithm. We do not fix the processing times yet, and no job completes during Phase~1. A \emph{release rule} decides, based on the schedule of the algorithm so far, when the next job is released and at which time~$T$ Phase~1 ends. The release rules are the core of our construction, and we define them in \Cref{sec:lower-known,sec:lower-unknown}. In this subsection, we assume that Phase~1 has ended at some time~$T$, and our goal is to understand what a release rule has to achieve.

Let $k$ be the number of jobs released in Phase~1, indexed by release order. At time~$T$, we give every job~$i$ the processing time $p_i\coloneqq e_i(T)+\varepsilon$ for some $\varepsilon>0$, which we call the \emph{residual}. With these processing times, no job completes by time~$T$ in the schedule of the algorithm. Hence, the set $A(T)$ of unfinished jobs of the algorithm at time~$T$ consists of the jobs $1,\ldots,k$, and each of them has remaining processing time~$\varepsilon$. Here and below, $A(T)$ and all other quantities at time~$T$ refer to the jobs of Phase~1 only, even if further jobs are released at time~$T$. Since no job completes by time~$T$ and the algorithm is deterministic and nonclairvoyant, it produces the observed schedule on $[0,T)$ on every instance that consists of these jobs and of further jobs released at time~$T$ or later. If the algorithm is told the number of jobs in advance, this holds for all such instances with that number of jobs. In this case, we fix the announced number throughout the construction and release the missing jobs only after Phase~2, so they do not affect the schedule before their release.

The algorithm thus has $k$ unfinished jobs at time~$T$. For a large ratio between the total flow time of the algorithm and the optimum, we want an offline schedule that has at most one unfinished job at time~$T$ and small total flow time. Our offline schedule is always first-in-first-out (FIFO), that is, it processes the jobs in release order as early as possible. The only exception is at most one job of Phase~1, which it may postpone until the end of Phase~2.

We say that a set of jobs in $A(T)$ \emph{can finish by~$T$} if some schedule completes all of them by time~$T$. The \emph{suffix} of job~$j$ consists of the jobs $j,\ldots,k$, and it \emph{fits} if
\begin{equation}\label{eq:lower-suffix}
    \sum_{i=j}^k p_i\le T-r_j\,.
\end{equation}
Note that all jobs in $A(T)$ can finish by~$T$ if and only if every suffix fits. The condition that every suffix fits is necessary because the jobs $j,\ldots,k$ are not released before time~$r_j$. For sufficiency, we process the jobs consecutively in release order such that the last job completes at time~$T$. Job~$j$ then starts at time $T-\sum_{i=j}^kp_i\ge r_j$.
FIFO completes every job no later than this schedule, because it also processes the jobs in release order and starts each of them as early as possible. The same argument applies to every subset of $A(T)$, with suffixes taken within the subset. Hence, if a set of jobs can finish by~$T$, then FIFO on these jobs alone finishes all of them by time~$T$. We call the total flow time of the FIFO schedule of the jobs in $A(T)$ their \emph{FIFO cost}.

\paragraph{Phase~2.}
In Phase~2, which starts at time~$T$, we release a \emph{stream} of jobs of processing time~$\varepsilon$, one job every $\varepsilon$ time units. The stream keeps at least $k$ jobs active in the schedule of the algorithm, whereas an offline schedule can serve every stream job immediately at its release. For the offline schedule to be cheap, we need two conditions on Phase~1, which we state for a job $h\in A(T)$ and a bound~$B$.
\begin{enumerate}[label=(C\arabic*), ref=(C\arabic*), before=\crefalias{enumi}{condition}]
    \item\label{cond:lower-cost} Both $T$ and the FIFO cost of the jobs in $A(T)$ are at most~$B$.
    \item\label{cond:lower-postpone} All jobs in $A(T)\setminus\{h\}$ can finish by~$T$.
\end{enumerate}
Under these conditions, the offline schedule we consider follows FIFO and postpones only job~$h$.
We now show that the two conditions enable us to release a stream forcing a competitive ratio in $\Omega(k)$.

\begin{lemma}\label{lem:lower-stream}
Consider the construction for Phase~1 described above with residual $\varepsilon>0$. Suppose that \cref{cond:lower-cost,cond:lower-postpone} hold for a job $h\in A(T)$ and a bound~$B$. Let $H\coloneqq\varepsilon\lceil B/\varepsilon\rceil$ be the bound~$B$ rounded up to a multiple of~$\varepsilon$, and append a stream of $H/\varepsilon$ jobs of processing time~$\varepsilon$, one job every $\varepsilon$ time units starting at time~$T$.
Then, the following three statements hold.
\begin{enumerate}[label=(\roman*), ref=\thetheorem(\roman*), before=\crefalias{enumi}{lemma}]
    \item\label{lem:lower-stream-i} The offline schedule that runs FIFO on the jobs in $A(T)\setminus\{h\}$, serves every stream job at its release, and processes~$h$ last has total flow time at most $4H$ and finishes all jobs by time $T+H+p_h$.
    \item\label{lem:lower-stream-ii} The total flow time of the algorithm until time $T+H$ is at least $kH$.
    \item\label{lem:lower-stream-iii} The two phases together release at most $k+B/\varepsilon+1$ jobs.
\end{enumerate}
\end{lemma}

\begin{proof}
(i) Deleting $h$ from the FIFO schedule of the jobs in $A(T)$ removes the flow time of~$h$, which is at least $p_h$, and does not delay any other job. FIFO on the jobs in $A(T)\setminus\{h\}$ therefore has total flow time at most $B-p_h$ by \cref{cond:lower-cost} and finishes by time~$T$ by \cref{cond:lower-postpone}. Serving each stream job at its release contributes $\varepsilon$ per job and thus $H$ in total. Then $h$ completes at time $T+H+p_h$, so its flow time is at most $T+H+p_h$. Since $T\le B$ by \cref{cond:lower-cost} and $B\le H$, the total flow time is at most $(B-p_h)+H+(T+H+p_h)\le4H$.

(ii) At time~$T$, the jobs in $A(T)$ have $k\varepsilon$ work left in the schedule of the algorithm. Each stream release adds $\varepsilon$ work, and the machine can process at most $\varepsilon$ before the next release or the end of Phase~2. Thus at least $k\varepsilon$ work remains throughout Phase~2, that is, during $[T,T+H]$. Every unfinished job has at most $\varepsilon$ work left, so at least $k$ jobs are unfinished at every time in Phase~2. Since Phase~2 has length~$H$, the total flow time of the algorithm until time $T+H$ is at least $kH$.

(iii) The two phases release $k+H/\varepsilon=k+\lceil B/\varepsilon\rceil\le k+B/\varepsilon+1$ jobs.
\end{proof}

For \cref{cond:lower-postpone}, we need a job~$h$ such that all other jobs of $A(T)$ can finish by~$T$. If every suffix fits, any job qualifies. The attained processing of a suffix always fits, because the algorithm processed it after the first release of the suffix. Hence, a suffix can fail to fit only because of the residuals. In this case, FIFO does not finish all jobs by time~$T$, and the offline schedule has to postpone a job beyond time~$T$. Our next lemma shows that postponing a job with large attained processing makes room for the residuals of all other jobs, provided that this job belongs to the last suffix that does not fit.

\begin{lemma}\label{lem:lower-postpone}
Consider the construction for Phase~1 described above with residual $\varepsilon>0$. Suppose that not every suffix fits, and let $j$ be the largest index whose suffix does not fit.
Then, the following three statements hold.
\begin{enumerate}[label=(\roman*), ref=\thetheorem(\roman*), before=\crefalias{enumi}{lemma}]
    \item\label{lem:lower-postpone-i} The capacity $\Lambda_j\coloneqq T-r_j-\sum_{i=j}^ke_i(T)$ that the algorithm spends on earlier jobs or leaves unused during $[r_j,T]$ satisfies $0\le \Lambda_j<(k-j+1)\varepsilon$.
    \item\label{lem:lower-postpone-ii} If a job $h$ with $j \le h \le k$ satisfies $e_h(T)\ge k\varepsilon$, then all jobs in $A(T)\setminus\{h\}$ can finish by~$T$.
    \item\label{lem:lower-postpone-iii} Let $s$ be an integer with $1\le s\le k-j+1$, and let $r_{k+1}\coloneqq T$. The capacity that the jobs $j,\ldots,j+s-1$ do not receive during $[r_j,r_{j+s}]$ satisfies $r_{j+s}-r_j-\sum_{i=j}^{j+s-1}e_i(r_{j+s})\le\Lambda_j$.
\end{enumerate}
\end{lemma}

\begin{proof}
For every job~$i$, the algorithm processes the jobs $i,\ldots,k$ only after time~$r_i$, so
\begin{equation}\label{eq:lower-attained}
    e_i(T)+\dots+e_k(T)\le T-r_i\,.
\end{equation}
For $i=j$, this gives $\Lambda_j\ge0$. Since the suffix of~$j$ does not fit, we have $T-r_j<\sum_{i=j}^ke_i(T)+(k-j+1)\varepsilon$, which proves~(i).

For~(iii), the jobs $j+s,\ldots,k$ are not released before time~$r_{j+s}$, so the left-hand side equals $r_{j+s}-r_j-\sum_{i=j}^{k}e_i(r_{j+s})$. During $[r_{j+s},T]$, the jobs $j,\ldots,k$ receive at most $T-r_{j+s}$ units of processing in total. Hence, the left-hand side is at most $T-r_j-\sum_{i=j}^{k}e_i(T)=\Lambda_j$.

For~(ii), we show that every suffix fits when $h$ is omitted, that is, we verify~\eqref{eq:lower-suffix} for the jobs in $A(T)\setminus\{h\}$. By the same argument as for all $k$ jobs, these jobs can then all finish by~$T$. For $i>j$, the suffix of~$i$ fits by the choice of~$j$, and omitting~$h$ does not increase its total processing time. For $i\le j$, the suffix of~$i$ contains~$h$. The attained processing of this suffix alone fits by~\eqref{eq:lower-attained}, and its residuals add up to at most $k\varepsilon\le e_h(T)$. Hence, without~$h$, its total processing time is at most
\[
    e_i(T)+\dots+e_k(T)-e_h(T)+k\varepsilon\le T-r_i\,.
    \qedhere
\]
\end{proof}

By \Cref{lem:lower-stream}, the two phases together release at most $k+B/\varepsilon+1$ jobs, and the ratio is at least $kH/(4H)=k/4$ if the instance ends with the stream. We will see that sufficiently small additional jobs at the end cost only a constant factor. To obtain a large ratio in terms of the total number of jobs, a release rule for Phase~1 therefore has to guarantee \cref{cond:lower-cost} with a small bound~$B$ and \cref{cond:lower-postpone} with a large residual~$\varepsilon$. If not every suffix fits, let $j$ be the largest index whose suffix does not fit. By \cref{lem:lower-postpone-ii}, it then suffices to find a job $h\ge j$ with attained processing at least $k\varepsilon$. \Cref{lem:lower-postpone-i,lem:lower-postpone-iii} will help us to find this job. Together, they show that the first $s$ jobs of the suffix of~$j$ receive all but less than $(k-j+1)\varepsilon$ of the capacity during $[r_j,r_{j+s}]$.

For $B\in O(k)$ and $\varepsilon\le1$, the two phases release $O(k/\varepsilon)$ jobs. In particular, the residual $\varepsilon \in\Theta(k^{-3/2})$ that we achieve in \Cref{sec:lower-known} gives $O(k^{5/2})$ jobs. We can thus choose $k\in\Theta(n^{2/5})$ and obtain a competitive ratio in $\Omega(n^{2/5})$.

\subsection{A Release Rule for a Known Number of Jobs}\label{sec:lower-known}

We now define the release rule for Phase~1 that proves \cref{thm:lower-two-fifths}. Our idea is to measure time by a clock, which is the total flow time of an auxiliary offline schedule that processes in release order exactly the work that the algorithm has done so far. We release the next job whenever the clock has advanced by one unit. The clock bounds the elapsed time and, up to the contribution of the residuals, the FIFO cost. Hence, \cref{cond:lower-cost} holds with $B\in O(k)$ if the residual is small. For \cref{cond:lower-postpone} with a residual $\varepsilon\in\Theta(k^{-3/2})$, we use that each unit of processing of a recently released job advances the clock only a little. If the capacity spent elsewhere contributes little to the advance of the clock, the recent jobs must therefore receive a lot of processing.

\paragraph{The clock.}
Phase~1 always starts with job~$1$ at time zero. Let~$\ell(t)$ count the releases up to and including time~$t$. Since no job completes during Phase~1, we have~$\ell(t)=a(t)$ throughout this phase. We say that $\ell$ jobs are \emph{present} at time~$t$ if $\ell(t)=\ell$. Fix a time~$t$ in Phase~1. Consider the schedule that processes the attained processing $e_1(t),\ldots,e_{\ell(t)}(t)$ consecutively in release order and ends at time~$t$. In this schedule, job~$i$ starts at time $t-\sum_{i'=i}^{\ell(t)}e_{i'}(t)\ge r_i$, since the algorithm processed all the attained processing of the jobs $i,\ldots,\ell(t)$ after time~$r_i$. It completes at time $t-\sum_{i'=i+1}^{\ell(t)}e_{i'}(t)$, and we use this completion time also if $e_i(t)=0$. Each $e_i(t)$ is thus subtracted in the completion times of the $i-1$ earlier jobs, so the total flow time of this schedule is
\[
    \Phi(t)\coloneqq\sum_{i=1}^{\ell(t)}(t-r_i)
         -\sum_{i=1}^{\ell(t)}(i-1)e_i(t)\,.
\]
We use $\Phi$ as the clock for the releases.

We can use the clock to bound the FIFO cost at the end of Phase~1. Indeed, suppose that Phase~1 ends at time~$T$ with $k$ jobs and that every job~$i$ has processing time $e_i(T)+\varepsilon$, where $\varepsilon>0$. We take the schedule above for $t=T$ and process every job for $\varepsilon$ additional time units, which shifts all later jobs. Job~$i$ then starts $(i-1)\varepsilon$ later and completes $i\varepsilon$ later. The resulting schedule is feasible and has total flow time $\Phi(T)+\varepsilon k(k+1)/2$, and FIFO completes every job no later. Hence, the FIFO cost of the jobs in $A(T)$ is at most $\Phi(T)+k^2\varepsilon$.

The rate of the clock depends on what the algorithm processes. Between two releases, taking the derivative shows that, at almost every time~$t$, the clock $\Phi$ grows at rate
\begin{equation}\label{eq:lower-clock-rate}
    \ell(t)-\sum_{i=1}^{\ell(t)}(i-1)y_i(t)
    =\sum_{i=1}^{\ell(t)}\bigl(\ell(t)-i+1\bigr)y_i(t)+\ell(t)\Bigl(1-\sum_{i=1}^{\ell(t)}y_i(t)\Bigr)\,,
\end{equation}
where $y_i(t)$ is the rate of job~$i$ at time~$t$. The right-hand side splits the capacity of the machine into the rates of the jobs and the unused capacity. Hence, with $\ell$ jobs present, each unit of processing of job $i$ contributes $\ell-i+1$ to $\Phi$, and each unit of unused capacity contributes $\ell$. We call these factors the \emph{weights} of job~$i$ and of unused capacity. The most recent job has weight~$1$, and the first job has weight~$\ell$. Thus, the clock runs slowly while the algorithm processes recent jobs, and fast while it processes old jobs or leaves capacity unused. A new release contributes zero to both sums in the definition of $\Phi$, so $\Phi$ is continuous. Every weight is at least $1$, so $\Phi$ grows at rate at least~$1$. Since $\Phi(0)=0$, we have $\Phi(t)\ge t$.

\paragraph{The release rule.}
Fix an integer $k\ge1$. The \emph{initial release rule}, which we modify in \Cref{sec:lower-unknown}, releases job $1$ at time zero and, with $\ell<k$ jobs present, releases job~$\ell+1$ when $\Phi$ first reaches $\ell$. With $k$ jobs present, it ends Phase~1 at the time~$T$ at which $\Phi$ first reaches~$k$. We set $r_{k+1}\coloneqq T$ and call $[r_\ell,r_{\ell+1}]$ the $\ell$th \emph{release interval}. Every release interval has positive finite length, because $\Phi$ is continuous, $\Phi(0) = 0$, and $\Phi(t)\ge t$. Since $\Phi(r_\ell)=\ell-1$ for all $1\le\ell\le k+1$, each release interval increases $\Phi$ by exactly $1$.

Whatever the algorithm does, this rule keeps Phase~1 short and FIFO cheap. Indeed, we have $T\le \Phi(T)=k$, and the FIFO cost of the jobs in $A(T)$ is at most $\Phi(T)+k^2\varepsilon=k+k^2\varepsilon$ for every residual~$\varepsilon$. Hence, \cref{cond:lower-cost} holds with $B = 4 k / 3$ if $\varepsilon \leq 1 / (3 k)$.

It remains to establish \cref{cond:lower-postpone}, that is, to find a job that the offline schedule can postpone. Consider $s$ consecutive release intervals. The clock advances by~$s$ during these intervals, and until the last of them ends, the $s$ jobs released at their beginnings have weight at most~$s$. If the capacity that the algorithm spends on earlier jobs or leaves unused contributes only a small part of this advance, these $s$ jobs therefore receive a total processing of at least about~$1$, and one of them receives at least about $1/s$. We use this idea from time~$r_j$ on, where $j$ is the largest index whose suffix does not fit, because \cref{lem:lower-postpone-i,lem:lower-postpone-iii} bound the capacity spent elsewhere from then on. The choice of~$s$ balances two effects. With more intervals, we obtain a better bound on the fraction of the advance~$s$ that the capacity spent elsewhere contributes, but we average the processing over more jobs.

\begin{lemma}\label{lem:lower-holder}
Consider the construction for Phase~1 with the initial release rule for $k\ge1$ jobs and a residual~$\varepsilon$ with $0<\varepsilon\le1/(3k^{3/2})$. Then \cref{cond:lower-postpone} holds for some job $h\in A(T)$.
\end{lemma}

\begin{proof}
If every suffix fits, all jobs can finish by~$T$, and any job~$h$ qualifies. Otherwise, let $j$ and $\Lambda_j \coloneqq T - r_j - \sum_{i = j}^k e_i(T)$ be as in \Cref{lem:lower-postpone}. Further, let $q\coloneqq k-j+1$ be the number of jobs in the suffix of~$j$, so that $\Lambda_j<q\varepsilon$ by \cref{lem:lower-postpone-i}. By \cref{lem:lower-postpone-ii}, it suffices to find a job $h\ge j$ with $e_h(T)>k\varepsilon$.

We look for this job among the first $s\coloneqq\lceil\sqrt q\rceil$ jobs of the suffix of~$j$, that is, among the jobs $j,\ldots,j+s-1$, which we call the \emph{new} jobs. Note that $1\le s\le q$, and that this choice keeps both $s$ and $q/s$ in $O(\sqrt q)$. Consider the interval $[r_j,r_{j+s}]$, where $r_{k+1}=T$. It consists of the $s$ consecutive release intervals that begin with the releases of the new jobs. We split the capacity $r_{j+s}-r_j$ of the machine in this interval into two parts. Let $P_{\mathrm{new}}\coloneqq\sum_{i=j}^{j+s-1}e_i(r_{j+s})$ be the total processing that the new jobs receive, and let $D\coloneqq(r_{j+s}-r_j)-P_{\mathrm{new}}$ be the remaining capacity. No job after job $j+s-1$ is released before time~$r_{j+s}$, so the algorithm spends this remaining capacity on the earlier jobs $1,\ldots,j-1$ or leaves it unused. By \cref{lem:lower-postpone-iii}, we have $D\le \Lambda_j<q\varepsilon$.

We now compare the advance of the clock during $[r_j,r_{j+s}]$ with $P_{\mathrm{new}}$ and~$D$. Each of the $s$ release intervals increases $\Phi$ by exactly~$1$, so $\Phi$ increases by exactly~$s$ during $[r_j,r_{j+s}]$. A release does not change~$\Phi$, so this increase is the integral of the rate~\eqref{eq:lower-clock-rate}. The weights are small for the new jobs. Indeed, at every time in $[r_j,r_{j+s})$, the number~$\ell$ of present jobs satisfies $\ell\le j+s-1\le k$. A new job~$i$ has $i\ge j$, so its weight is always $\ell-i+1\le s$. The earlier jobs and unused capacity have weight at most $\ell\le k$. Therefore, the $P_{\mathrm{new}}$ units of processing of the new jobs increase $\Phi$ by at most $sP_{\mathrm{new}}$, and the remaining $D$ units of capacity increase $\Phi$ by at most $kD$. We obtain
\[
    s=\Phi(r_{j+s})-\Phi(r_j)\le sP_{\mathrm{new}}+kD\,.
\]
Since $D$ is small, the clock can thus advance by~$s$ only if the new jobs receive a lot of processing. Precisely, we divide by~$s$ and use $D<q\varepsilon$, then $q/s\le\sqrt q\le\sqrt k$, and finally $\varepsilon\le1/(3k^{3/2})$. This gives
\[
    P_{\mathrm{new}}\ge1-\frac{kD}{s}
    >1-\frac{kq\varepsilon}{s}
    \ge1-k^{3/2}\varepsilon\ge\frac23\,.
\]

The $s$ new jobs share the processing $P_{\mathrm{new}}$, so some new job~$h$ has $e_h(r_{j+s})>2/(3s)$. Because $s\le\sqrt q+1\le2\sqrt k$ and $k\varepsilon\le1/(3\sqrt k)$, we have $2/(3s)\ge1/(3\sqrt k)\ge k\varepsilon$. Attained processing does not decrease over time, so $e_h(T)\ge e_h(r_{j+s})>k\varepsilon$.
\end{proof}

\begin{proof}[Proof of \Cref{thm:lower-two-fifths}]
Fix $n\ge6$, and tell the algorithm in advance that the instance has exactly $n$ jobs. Choose $k\coloneqq\lfloor(n/6)^{2/5}\rfloor$, so that $k\ge1$ and $6k^{5/2}\le n$. Run the initial release rule for $k$ jobs until Phase~1 ends at time~$T$, and give each job~$i$ the processing time $e_i(T)+\varepsilon$, where $\varepsilon\coloneqq1/(3k^{3/2})$. By \Cref{lem:lower-holder}, \cref{cond:lower-postpone} holds for some job~$h$. Moreover, \cref{cond:lower-cost} holds with $B = 4 k / 3$, since $T\le k$ and the FIFO cost of the $k$ jobs is at most $k+k^2\varepsilon\le4k/3$. We append the stream of \Cref{lem:lower-stream}, so that Phase~2 has length $H=\varepsilon\lceil B/\varepsilon\rceil$. Since $B/\varepsilon=4k^{5/2}$, the lemma shows that the two phases use at most $k+4k^{5/2}+1\le6k^{5/2}\le n$ jobs, the total flow time of the algorithm until time $T+H$ is at least $kH$, and the offline schedule has total flow time at most $4H$ and finishes all jobs by time $T+H+p_h$.

The instance must have exactly $n$ jobs, so we \emph{pad} it. We release the missing jobs after time $T+H+p_h$, with a common processing time $\delta$, where $0<\delta\le H/n$, and one job every $\delta$ time units. The announced number is $n$ from the start, and the additional jobs are released after time $T+H$, so the schedule of the algorithm until time $T+H$ does not change. Its total flow time is thus still at least $kH$. The offline schedule serves every additional job immediately, which adds $\delta$ per job and thus at most $n\delta\le H$ to its total flow time. Hence, the ratio is at least $kH/(5H)=k/5\in\Omega(n^{2/5})$. 
\end{proof}

\subsection{A Release Rule for an Unknown Number of Jobs}\label{sec:lower-unknown}

If the algorithm does not know the number of jobs, we can end the construction in two ways. We can append the stream of Phase~2 as before, or we can stop right after Phase~1. During Phase~1, the algorithm cannot tell which ending follows. We use this freedom to raise the threshold that the clock has to reach before the next release. If a suffix does not fit, the algorithm spends little capacity on earlier jobs or idling after the first release of this suffix, so the additional advance of the clock has to come from more processing of recent jobs. For the parameters that we choose below, this allows a larger residual in \cref{cond:lower-postpone} than in \Cref{sec:lower-known} and thus, for large instances, fewer jobs in the stream. However, a higher threshold also allows a higher FIFO cost. To control it, we raise the threshold by the total flow time of the algorithm so far, divided by a parameter~$R$. If this amount reaches the number of released jobs, the flow time of the algorithm is at least of order~$R$ times the FIFO cost, and we stop right after Phase~1. Otherwise, the threshold is at most twice the number of released jobs, so \cref{cond:lower-cost} still holds with $B\in O(k)$, and we append the stream.

\paragraph{The release rule.}
Fix a target of $K\ge1$ jobs for Phase~1 and a parameter $R\ge1$. As in \Cref{sec:lower-known}, Phase~1 starts with job~$1$ at time zero, $\ell(t)=a(t)$ counts the releases so far, and $\Phi$ is the clock. Let
\[
    Y(t)\coloneqq\frac1{R}\int_0^t \ell(\tau)\,d\tau\,.
\]
Since no job completes during Phase~1, $Y(t)$ is the total flow time of the algorithm until time~$t$, divided by~$R$. With $\ell$ jobs present, the \emph{raised release rule} waits until $\Phi$ first reaches $\ell+Y$ instead of~$\ell$. It then releases job $\ell+1$ if $\ell<K$, and it ends Phase~1 if $\ell=K$. In addition, it ends Phase~1 as soon as $Y$ reaches~$\ell$, and this event has priority in a tie. In this case, we say that Phase~1 \emph{stops early}.

As in \Cref{sec:lower-known}, a \emph{release interval} lasts from one release to the next release or to the end of Phase~1. Each release interval has finite length because $Y$ is $0$ at the beginning of Phase~1, increases at rate $\ell/R>0$ while $\ell$ jobs are present, and thus reaches~$\ell$ unless the interval ends before. When job~$\ell+1$ with $\ell\ge1$ is released, we have $\Phi=\ell+Y$ and $Y<\ell<K$. At time~$r_{\ell+1}$, there are $\ell+1$ jobs present, and both $\Phi-Y$ and~$Y$ are at most~$\ell$ and thus smaller than~$\ell+1$. Since $\Phi$ and~$Y$ are continuous, the release interval starting at time~$r_{\ell + 1}$ has positive length. The same holds for the first release interval, because $\Phi(0)=Y(0)=0$. Moreover, $\Phi-Y$ equals $\ell-1$ at the release time~$r_\ell$ of every job~$\ell$, so each release interval that ends with $\Phi=\ell+Y$ increases $\Phi-Y$ by exactly~$1$. Since a release interval with $\ell$ jobs present ends as soon as $Y$ reaches~$\ell$ or $\Phi$ reaches~$\ell+Y$, at every time~$t$ in Phase~1, we have
\begin{equation}\label{eq:lower-clock-bound}
    Y(t)\le \ell(t)\qquad\text{and}\qquad \Phi(t)\le \ell(t)+Y(t)\le2\ell(t)\,.
\end{equation}

Let $T$ be the end of Phase~1, and let $k\le K$ be the number of jobs released by then. We give every job~$i$ the processing time $p_i\coloneqq e_i(T)+\varepsilon$ with the residual $\varepsilon\coloneqq1/(2KR)$. By~\eqref{eq:lower-clock-bound}, we have $T\le\Phi(T)\le2k$. Moreover, $k\le K$ and $R\ge1$ give $k^2\varepsilon\le k/2$. As in \Cref{sec:lower-known}, the FIFO cost of the jobs in $A(T)$ is thus at most $\Phi(T)+k^2\varepsilon\le3k$. Hence, \cref{cond:lower-cost} holds with $B=3k$, whether Phase~1 stops early or not.

If Phase~1 does not stop early, we append the stream, and it remains to establish \cref{cond:lower-postpone}. The argument is essentially the same as for \Cref{lem:lower-holder}, with the clock $\Phi-Y$ in place of~$\Phi$. With $\ell$ jobs present, $Y$ increases at rate $\ell/R$, so every weight is smaller by $\ell/R$. As before, we consider $s$ consecutive release intervals that start with the release of job~$j$, where $j$ is the largest index whose suffix does not fit. At least $j$ jobs are present throughout. For $s\le1+j/R$, the $s$ jobs released at the beginnings of these intervals thus have weight at most $s-j/R\le1$ instead of~$s$ until the last interval ends. If the capacity spent elsewhere contributes only a small part of the advance~$s$ of the clock, these jobs therefore receive a total processing of order at least~$s$ instead of~$1$, and one of them receives at least a constant amount instead of order~$1/s$.

\begin{lemma}\label{lem:lower-raised}
Consider the construction for Phase~1 with the raised release rule for $K\ge1$, $R\ge1$, and the residual $\varepsilon=1/(2KR)$, and assume that Phase~1 does not stop early. Then \cref{cond:lower-postpone} holds for some job $h\in A(T)$.
\end{lemma}

\begin{proof}
Since Phase~1 does not stop early, it ends with $K$ jobs, and every release interval increases $\Phi-Y$ by exactly~$1$. If every suffix fits, any job~$h$ qualifies. Otherwise, let $j$ and $\Lambda_j \coloneqq T - r_j - \sum_{i = j}^K e_i(T)$ be as in \Cref{lem:lower-postpone}, and let $q\coloneqq K-j+1$ be the number of jobs in the suffix of~$j$, so that $\Lambda_j<q\varepsilon$ by \cref{lem:lower-postpone-i}. By \cref{lem:lower-postpone-ii}, it suffices to find a job $h\ge j$ with $e_h(T)>K\varepsilon$.

We proceed as in the proof of \Cref{lem:lower-holder}, with the clock $\Phi-Y$ in place of~$\Phi$ and a different number~$s$ of new jobs. We need $s-1\le j/R$ to keep the weights of the new jobs small, and $jq\varepsilon\le s/2$ to limit the contribution of the remaining capacity. Let $s\coloneqq\lceil2jq\varepsilon\rceil=\lceil jq/(KR)\rceil$. Since $j\le K$, $q\le K$, and $R\ge1$, we have $1\le s\le q$, $s-1<jq/(KR)\le j/R$, and $jq\varepsilon\le s/2$. Again, we call the jobs $j,\ldots,j+s-1$ the \emph{new} jobs and consider the interval $[r_j,r_{j+s}]$, where $r_{K+1}\coloneqq T$. It consists of the $s$ consecutive release intervals that begin with the releases of the new jobs. Let $P_{\mathrm{new}}\coloneqq\sum_{i=j}^{j+s-1}e_i(r_{j+s})$ be the total processing that the new jobs receive, and let $D\coloneqq(r_{j+s}-r_j)-P_{\mathrm{new}}$ be the remaining capacity of the machine in this interval, which the algorithm spends on the earlier jobs $1,\ldots,j-1$ or leaves unused. By \cref{lem:lower-postpone-iii}, we again have $D\le \Lambda_j<q\varepsilon$.

We now compare the advance of the clock $\Phi-Y$ during $[r_j,r_{j+s}]$ with $P_{\mathrm{new}}$ and~$D$. Each of the $s$ release intervals increases $\Phi-Y$ by exactly~$1$, so $\Phi-Y$ increases by exactly~$s$ during $[r_j,r_{j+s}]$. A release changes neither $\Phi$ nor~$Y$, so this increase is the integral of the rate of $\Phi-Y$. With $\ell$ jobs present, $\Phi$ grows at rate~\eqref{eq:lower-clock-rate}, and $Y$ grows at rate $\ell/R$. The rates of the jobs and the rate of unused capacity add up to~$1$. Passing from $\Phi$ to $\Phi-Y$ therefore subtracts $\ell/R$ from every weight, including the weight of unused capacity. We call the results the \emph{reduced weights}. That is, each unit of processing of job~$i$ contributes its reduced weight $\ell-i+1-\ell/R$ to $\Phi-Y$, and each unit of unused capacity contributes the reduced weight $\ell-\ell/R$. Reduced weights can be negative, but we only need upper bounds on them. At every time in $[r_j,r_{j+s})$, the number~$\ell$ of present jobs satisfies $j\le\ell\le j+s-1$. A new job~$i$ has $i\ge j$, so $\ell-i+1\le s$ and $\ell/R\ge j/R$, and its reduced weight is always at most $s-j/R\le1$, using $s-1<jq/(KR)\le j/R$. The earlier jobs and unused capacity have reduced weight at most $\ell-\ell/R\le j+s-1-j/R\le j$, again using $s-1\le j/R$. Therefore, the $P_{\mathrm{new}}$ units of processing of the new jobs contribute at most $P_{\mathrm{new}}$ to $\Phi-Y$, and the remaining $D$ units of capacity contribute at most $jD$. We obtain
\[
    s=\bigl(\Phi(r_{j+s})-Y(r_{j+s})\bigr)-\bigl(\Phi(r_j)-Y(r_j)\bigr)\le P_{\mathrm{new}}+jD\,.
\]
We use $D<q\varepsilon$ and then $jq\varepsilon\le s/2$. This gives
\[
    P_{\mathrm{new}}\ge s-jD
    >s-jq\varepsilon
    \ge\frac{s}{2}\,.
\]

The $s$ new jobs share the processing $P_{\mathrm{new}}$, so some new job~$h$ has $e_h(r_{j+s})>1/2$. Because $R\ge1$, we have $K\varepsilon=1/(2R)\le1/2$. Attained processing does not decrease over time, so $e_h(T)\ge e_h(r_{j+s})>1/2\ge K\varepsilon$.
\end{proof}

We now combine the two endings. The following lemma bounds the ratio and the number of jobs in both cases.

\begin{lemma}\label{prop:lower-alternatives}
Fix an integer $K\ge1$ and a real parameter $R\ge1$. For every deterministic nonclairvoyant algorithm that does not know the number of jobs in advance, there is
\begin{enumerate}[(i)]
    \item an instance with exactly $K$ jobs and ratio at least $R/4$, or
    \item an instance with $n$ jobs, where $K\le n\le K+6K^2R+1$, and ratio at least $K/4$.
\end{enumerate}
\end{lemma}

\begin{proof}
Run Phase~1 with the raised release rule for $K$ and~$R$, and let $T$, $k = a(T)$, and $\varepsilon=1/(2KR)$ be as above.

Suppose first that Phase~1 stops early. Then $Y(T)=k$, so the total flow time of the algorithm until time~$T$ is exactly $kR$. We end the construction without a stream. Our offline schedule is FIFO, which has total flow time at most $3k$ by \cref{cond:lower-cost}. To obtain exactly $K$ jobs, we pad the instance as in the proof of \cref{thm:lower-two-fifths} but now using a common processing time $\delta'$ with $0<\delta' \leq k / K$. We release the $K-k$ missing jobs one every $\delta'$ time units, after time~$T$ and after FIFO has finished the $k$ jobs of Phase~1. This does not change the schedule of the algorithm until time~$T$. FIFO serves each missing job immediately, which adds at most $(K-k)\delta'\le k$ to its total flow time. The resulting ratio is at least
\[
    \frac{kR}{3k+k}=\frac{R}{4}\,.
\]
This is outcome~(i).

Suppose now that Phase~1 does not stop early. Then $k=K$, \cref{cond:lower-cost} holds with $B=3K$, and \cref{cond:lower-postpone} holds for some job~$h$ by \Cref{lem:lower-raised}. We append the stream of Phase~2. Since $B/\varepsilon=6K^2R$, \Cref{lem:lower-stream} shows that the instance has at most $K+6K^2R+1$ jobs and ratio at least $KH/(4H)=K/4$, where $H$ is the length of Phase~2. This is outcome~(ii).
\end{proof}

It remains to choose~$R$. For $R=K^\gamma$ with a constant $\gamma>0$, outcome~(i) gives a ratio in $\Omega(K^\gamma)$ with $K$ jobs, and outcome~(ii) gives a ratio in $\Omega(K)$ with $O(K^{2+\gamma})$ jobs. In terms of the number~$n$ of jobs of the instance, these ratios are in $\Omega(n^\gamma)$ and $\Omega(n^{1/(2+\gamma)})$. The algorithm determines which outcome occurs, so we can only guarantee the smaller of the two exponents. It is largest when they are equal, that is, for $\gamma=\sqrt2-1$, as in the upper bound in~\Cref{sec:combining}.

\begin{proof}[Proof of \Cref{thm:lower-sqrt-two}]
Set $\gamma\coloneqq\sqrt2-1$, so $\gamma(2+\gamma)=1$. Fix an integer $n_0\ge1$ and apply \Cref{prop:lower-alternatives} with $K=n_0$ and $R=K^\gamma$. In outcome~(i), $n=K$ and the ratio is at least $R/4=n^\gamma/4$. In outcome~(ii), $n\le K+6K^{2+\gamma}+1\le8K^{2+\gamma}$, so $n^\gamma \leq 8^\gamma K$, and the ratio is at least $K/4\ge(n/8)^\gamma/4$. Since $4\cdot8^\gamma<10$, both outcomes give an instance with $n_0\le n\le8n_0^{1+\sqrt2}$ jobs and ratio at least $n^\gamma/10$. Since $n_0$ is arbitrary, the algorithm is not $o(n^\gamma)$-competitive.
\end{proof}

\section*{Acknowledgments}

This research was funded by the Deutsche Forschungsgemeinschaft (DFG, German Research Foundation) under Germany's Excellence Strategy -- The Berlin Mathematics Research Center MATH$^+$ (EXC-2046/1, EXC-2046/2, project ID: 390685689).

\section*{AI Declaration}

We first obtained, without the help of AI, a deterministic nonclairvoyant algorithm based on Shortest Elapsed Time First with a competitive ratio in~$O(n^{11/12})$. ChatGPT~6 Astra improved the bound for this algorithm to~$O(n^{2/3}\log n)$. It also assisted with the lower bounds in~\Cref{sec:general-lower}. Later, ChatGPT~6.3 Astra improved our algorithmic results to the competitive ratios in~\Cref{thm:intro-main,thm:intro-knownn}. We used Claude Opus~5.5 and~5.6 to assist us in writing technical parts.
All authors take full responsibility for the content of this paper.

\printbibliography

\appendix
\crefalias{section}{appendix}

\section{Identical Parallel Machines}\label{sec:parallel}

We extend both algorithms to~$m$ identical machines of unit speed. We allow preemption, migration, and time sharing. At every time~$t$, the rates must satisfy~$0\le y_j(t)\le1$ for each job~$j$ and~$\sum_j y_j(t)\le m$. We denote the minimum total flow time on instance~$I$ in this model by~$\opt_m(I)$, abbreviated to~$\opt_m$.

\begin{theorem}\label{thm:parallel}
For every~$m\ge1$, there are deterministic nonclairvoyant algorithms for minimizing the total flow time on~$m$ identical parallel machines with the following competitive ratios.
\begin{enumerate}[(i)]
    \item Without knowing~$n$, the competitive ratio is in~$O(\max\{1,n/m\}^{\sqrt2-1})$.
    \item Given~$N\ge n$, the competitive ratio is in~$O(1+(\bar N\log \bar N)^{2/5})$, where~$\bar N\coloneqq\max\{1,N/m\}$.
\end{enumerate}
\end{theorem}

We divide job counts, total work, and total flow time by~$m$. Bars denote normalized counts, such as~$\bar a(t)=a(t)/m$, $\bar r(t)=r(t)/m$, and~$\bar c(t)=c(t)/m$. Time, individual attained processing, and restart counts are unchanged. The single-machine argument then applies whenever all machines are busy. Three things need extra care, namely, times with fewer than~$m$ active jobs, the processing of individual jobs, which can now exceed the normalized total work, and children too small to occupy all machines.

\paragraph{The algorithm.}
Use normalized sizes in~\Cref{sec:algorithm-overview} and in the formulas for the processing bounds and the threshold in~\Cref{sec:future,sec:selection}. A group of scale~$k$ fills at~$mM_k$ jobs, a restart at that scale requires~$mD_k$ processing of its parent, the child closes if the parent has at most $m M_{k / 2} / 2$ original jobs left, and the cap on each job at scale~$k>1$ is still~$B_k$. A phase ends when~$\lb(t)\coloneqq\opt_m(I_t)/m$ reaches~$F$. SRPT need not be optimal anymore, but~$\lb(t)$ still depends only on the observed releases and processing, and it still never decreases and grows continuously. The first phase again starts with~$F=16\lb(t)$ at the end of the initialization. For a known bound use~$\bar N$ in place of~$N$ in~\Cref{sec:knownn}.

When a group runs, give each running job rate~$\min\{1,1/\bar r(t)\}$. During initialization and whenever only the bottom group is present, run all active jobs. Otherwise, run the child if both~$\bar c(t)>h(t)$ and~$\bar c(t)\ge1$. If at least one of these two \emph{tests} fails, run the parent. All other rules are unchanged.

\begin{proof}[Proof of \Cref{thm:parallel}]
We follow the single-machine analysis in its order and say what changes. Fix a phase of value~$F$ with end~$T$ and an optimal schedule~$\sigma$ for~$I_T$ on the actual machines, and write~$\bar a^\sigma(t)=a^\sigma(t)/m$, where~$a^\sigma(t)$ is the number of active jobs at time~$t$ in~$\sigma$. Since each job has rate at most one, its flow time is at least its processing time. Hence~\eqref{eq:observed} and~\eqref{eq:horizon} hold in normalized units, that is,
\begin{equation*}
    \frac1m\sum_je_j(T)\le F\qquad\text{and}\qquad\int_0^\infty\bar a^\sigma(t)\,dt=\lb(T)\le F\,.
\end{equation*}

\emph{Phase values.} Every phase starts with~$F=16\lb(t)$, so~\eqref{eq:phase-values} holds with~$\opt_m/m$ in place of~$\opt$. Let~$t$ be the end of the initialization, with~$\ell$ initial jobs that have received~$\delta$ units of processing each, and let~$\bar\ell=\ell/m$. The normalized flow time of the initialization is~$\bar\ell\max\{1,\bar\ell\}\delta$. We have~$\lb(t)\ge\bar\ell\delta$, which is the normalized work done. Moreover, in every schedule for~$I_t$ the~$i$th completion among the~$\ell$ initial jobs occurs at least~$i\delta/m$ after their common release date, by the total capacity bound. Summing and dividing by~$m$ gives
\begin{equation}\label{eq:parallel-init}
    \lb(t)\ge\frac{\bar\ell^2\delta}2\,.
\end{equation}
Thus the initialization costs at most~$2\lb(t)\le2\opt_m/m$ in normalized flow time.

\emph{Utilization.} By the closure rule, a running parent has more than~$mM_{k/2}/2\ge m$ original jobs. A running child has at least~$m$ jobs by the additional test whether $\bar c(t)\ge1$. Thus all machines are busy throughout every open round whenever at least~$m$ jobs are active. If fewer jobs are active, each job runs at rate one.

\emph{Individual processing.} Suppose that fewer than~$m$ jobs are active at some time. Then no round is open, so all of them are in the bottom group, or will be inserted there first if this happens during initialization. They stay there until they complete. Indeed, within a phase no job moves up, and at each rebuild they come first, since they are fewer than~$m$ jobs of the old bottom group and were released before all others. Consequently, whenever a job~$j$ is above the bottom at time~$t$, all machines have been busy since its release, and so
\begin{equation}\label{eq:parallel-individual}
    e_j(t)\le t-r_j\le\frac1m\sum_ie_i(t)\,.
\end{equation}

\emph{The gap and future processing.} References are now schedules on the~$m$ machines, where~$(T,\sigma)$ is again arbitrary in~\Cref{lem:gap} and in the start conditions, and we divide~$R_{k,\theta}$, $R^\sigma_\theta$, and~$\Delta_{k,\theta}$ by~$m$. \Cref{lem:entry} holds with the same proof. For~$k>1$ all machines are busy while a round at scale~$k$ is open, so the proofs of~\Cref{lem:gap,lem:future} carry over. The proof of~\Cref{lem:gap} for~$k=1$ does not carry over, since some machines can be idle while only the bottom group is present. We avoid this case. It was used twice, for~\Cref{lem:future} with~$k=1$ and for the start condition~\eqref{eq:start-gap} with~$k=2$. For~$k=1$, the bound of~\Cref{lem:future} follows directly from the bound~$F=D_1$ on the normalized work. We treat~\eqref{eq:start-gap} with~$k=2$ below.

\emph{Returns and sharing.} The parent still runs only its original jobs. Each restart requires~$D_k$ normalized processing, so~\eqref{eq:restarts} holds with~$\bar a^\sigma(u)$. A restart at time~$t$ returns a normalized number of at most~$\max\{1,h(t^-)\}$ jobs, where~$h(t^-)$ denotes the threshold just before the restart. Hence the sharing bound of~\Cref{lem:eligible} holds, and a restart with~$h(t^-)\ge1$ returns no more than there. A restart with~$h(t^-)<1$ returns a normalized number of at most one. It has scaled age below~$1/k$ by the term~$w(t)$ in~\eqref{eq:threshold}, that is, age below~$F/(k\rho_k)$. Since the~$i$th restart of a round has age at least~$iD_k$, there are fewer than~$F/(k\rho_kD_k)=\lambda_k^3/k\le\sqrt k$ such restarts. The normalized number of returns in a round is therefore at most~$142k$.

\emph{Counting moves.} At a closure, the child has normalized size at most~$k$. The proof of~\Cref{lem:caps} applies with~$n/m$ in place of~$n$, since each job contributes at most~$B_k/m$ to the normalized processing at scale~$k$. For a known bound,~$\bar N\ge n/m$ gives the last condition in~\eqref{eq:lambda-properties}. The normalized number of moves in a round is thus at most~$(142+84+1)k=227k<M_{k/2}/4$, so~\Cref{lem:sizes}, the size bound~\eqref{eq:size-bound}, and~\eqref{eq:active} hold in normalized units. Feasibility follows as in~\Cref{lem:feasible}. Whenever any job is active, the aggregate rate in the original units is at least one, so all jobs finish by~$\max_j r_j+\sum_j p_j$.

\emph{Every phase is regular.} We adapt the proof of~\Cref{lem:phases}. In the first phase, a survivor at scale~$k>1$ or above again requires~$\bar\ell\ge k$, so~$B_k\ge16\lb(t)/k^2\ge8\delta$ by~\eqref{eq:parallel-init}. All machines were busy since the first release, and the gap is again nonpositive. In a later phase, the proof carries over for~$k\ge4$. For~$k=2$ it would use the case~$k=1$ of~\Cref{lem:gap}, so we argue directly. Let~$t_0$ be the start of the phase. The normalized work done before time~$t_0$ is at most the old phase value~$F/16$. By~\eqref{eq:parallel-individual} this also bounds the attained processing of each survivor placed above the bottom, and~$F/16\le B_2/2$. This gives~\eqref{eq:start-entry}. For~\eqref{eq:start-gap}, let~$s$ be the earliest release date of a survivor placed in~$A_{\ge2}$. By~\eqref{eq:parallel-individual},~$t_0-s\le F/16$. The reference schedule can process these survivors only after time~$s$, with total normalized rate at most one. Thus~$\Delta_{2,\theta}(t_0)\le t_0-s\le F/16\le D_2$.

\emph{Total flow time.} Times with fewer than~$m$ active jobs cost at most~$\sum_jp_j/m\le\opt_m/m$ in normalized flow time, since each active job runs at rate one. At all other times all machines are busy, and~\eqref{eq:active} bounds~$\bar a(t)$ by~$O(k)$ when scale~$k$ runs. Let~$V=n/(mk)$. There are at most~$4n/(mM_{k/2})\le V/8$ rounds at scale~$k>1$ per phase, so we obtain the set~$W$ analogously to~\Cref{lem:time}. On~$W$, divide all rates by~$m$. Now~$m\bar r(t)$ jobs share one unit of capacity equally and the bound on further processing in these units is~$2D_k+4B_k/\tau$. Thus~\Cref{lem:charging} gives
\begin{equation*}
    m\int_W \bar r(t)\,dt\le 2n\left(2D_k+\frac{4B_k}{\tau}\right)\,.
\end{equation*}
Dividing by~$m$ gives~\eqref{eq:duration} and hence the bound of~\Cref{lem:time} in normalized units. Summing as in~\Cref{sec:combining,sec:known-ratio} and multiplying both costs by~$m$ gives the claimed ratios.
\end{proof}

\end{document}